\documentclass[a4paper,onecolumn,11pt,unpublished]{quantumarticle}
\pdfoutput=1
\usepackage[utf8]{inputenc}
\usepackage[english]{babel}
\usepackage[T1]{fontenc}
\usepackage{amsmath,amssymb,amsthm,mathtools}
\usepackage{booktabs}
\usepackage{pgfplots}
\pgfplotsset{compat=1.17}
\usetikzlibrary{arrows.meta,positioning}
\usepackage[numbers]{natbib}
\usepackage[hidelinks]{hyperref}
\AtBeginDocument{\normalfont}

\newtheorem{theorem}{Theorem}[section]
\newtheorem{proposition}[theorem]{Proposition}
\newtheorem{lemma}[theorem]{Lemma}
\newtheorem{corollary}[theorem]{Corollary}
\theoremstyle{definition}
\newtheorem{definition}[theorem]{Definition}
\newtheorem{remark}[theorem]{Remark}
\newtheorem{example}[theorem]{Example}

\newcommand{\F}{\mathbb{F}}
\newcommand{\Rad}{\operatorname{Rad}}
\newcommand{\wt}{\operatorname{wt}}
\newcommand{\Ktau}{K_\tau}
\newcommand{\dZ}{d_Z}
\newcommand{\dX}{d_X}
\newcommand{\CL}{C_{\mathcal L}}
\newcommand{\Tr}{\operatorname{Tr}}
\newcommand{\one}{\mathbf 1}

\begin{document}

\title{Asymptotically good qutrit codes with a transversal single-qutrit non-Clifford gate}
\author{Shiroman Prakash}
\affiliation{Department of Physics and Computer Science, Dayalbagh Educational Institute, Agra 282005, India}
\maketitle

\begin{abstract}
Asymptotically good codes with a transversal single-qudit non-Clifford gate allow magic state
distillation with constant overhead. For qutrits, the cubic phase gate is a Pauli operator, and the
natural non-Clifford gate is $U = \operatorname{diag}(1, \zeta, \zeta^{-1})$ with
$\zeta = e^{2\pi i/9}$, the qutrit analogue of $T$. We construct asymptotically good qutrit CSS codes
on which transversal $U$ acts, up to a Pauli correction, as $\bar U$ on every logical qutrit, with
rate $R$ and relative $Z$-distance $\delta_Z \ge 1/54 - 5R/12$. The construction maps algebraic
geometry codes over $\F_{81}$ to qutrit codes, using the fact that every symmetric trilinear form over
$\F_3$ is a sum of cubes. The codes distill the magic state $U|+\rangle$ with constant overhead. At low
rate, decoding is efficient, given bases of Riemann--Roch spaces. We also give a variant that can be
constructed in polynomial time.
\end{abstract}

\section{Introduction}\label{sec:intro}

Codes with a transversal non-Clifford gate are useful for magic state distillation with low overhead
\cite{BravyiKitaev,BravyiHaah}. A CSS code on which a non-Clifford gate such as $T$ is transversal turns $N$ noisy magic states into $K$ less noisy magic states, and if its $Z$-distance is $\dZ$, it suppresses the input error from $\varepsilon$ to
$O(\varepsilon^{\dZ})$ \cite{BravyiHaah}. The overhead of distillation is therefore set by the
parameters $[[N, K, \dZ]]$ of the code. For \emph{asymptotically good} codes, whose rate $K/N$ and relative distance
$\dZ/N$ are bounded away from zero, it is sublogarithmic \cite{GolowichGuruswami}, and constant when
postselection is replaced by decoding \cite{WHY}.

Asymptotically good codes with a transversal non-Clifford gate are now known for qubits \cite{WHY,GolowichGuruswami,Nguyen,SanJose}, and for qudits in every
characteristic $p \ge 5$, with the cubic phase gate $|j\rangle \mapsto e^{2\pi ij^3/p}|j\rangle$ and its
analogues over $\F_{p^r}$ \cite{GolowichGuruswami}. Here we turn our attention to qutrits. Qudits of odd prime dimension are attractive for fault tolerance
\cite{CampbellEnhanced,HowardContextuality}, and short qutrit codes already distill with lower overhead
than qubit codes of comparable length \cite{CampbellAnwarBrowne,KrishnaTillich,PrakashSaha,SahaPrakash}.
Qutrit hardware is also maturing. Superconducting processors have benchmarked single-qutrit gates and
high-fidelity entangling gates \cite{BlokQutrit,MorvanQutritRB,GossQutrit}, trapped-ion processors
operate natively on qudits \cite{RingbauerQudit,HrmoQudit}, and a logical qutrit has been
error-corrected beyond break-even \cite{BrockQudit}.

For qutrits, the cubic phase gate is the Pauli operator $Z$, since $j^3 = j$ in $\F_3$, and the
asymptotically good qutrit codes with a transversal non-Clifford gate that we know of implement
$CCZ$ across three code blocks \cite{GolowichGuruswami}. 
In this paper, we construct an asymptotically good family of qutrit codes with the transversal single-qutrit gate
\[
  U = \operatorname{diag}(1, \zeta, \zeta^{-1}), \qquad \zeta = e^{2\pi i/9},
\]
of Howard and Vala \cite{HowardVala}, the qutrit analogue of $T$. We follow San-Jos\'e's binary
construction \cite{SanJose} closely, with algebraic geometry outer codes on a tower, an inner map
defined by a trace identity, puncturing, and decoding through the adjoint of the inner map. 

First, we give a simple condition for transversal $U$ to preserve a qutrit CSS code. For qubits,
transversal $T$ on a triorthogonal code needs conditions on both pairs and triples of rows
\cite{BravyiHaah}. For qutrits, a condition on triples is enough. Suppose that
$\sum_l a_l b_l c_l = 0$ in $\F_3$ whenever $X(a)$ is a stabilizer and $X(b)$, $X(c)$ preserve the
code space. Then $U^{\otimes N}$ preserves the code space, up to a Pauli correction
(Proposition~\ref{prop:qutritgate}). This was shown for triorthogonal codes in \cite{PrakashCyclic},
and for $p \ge 5$ the cubic conditions were obtained independently in \cite{SahaNotes}. In a
triorthogonal code, the logical gate acts on each logical qutrit separately. In general, the logical
gate can also couple logical qutrits, through two-qutrit gates and $CCZ$. We determine the logical
gate, up to Pauli operators, from the triple overlaps of the logical operators
(Section~\ref{sec:gate}).

Second, we turn codes over $\F_{81}$ into qutrit codes. For this step, we need a map that carries triple products
over $\F_{81}$ to triple overlaps modulo $3$. We give an $\F_3$-linear map $\varphi : \F_{81} \to \F_3^9$ with
$\sum_p \varphi_p(a)\varphi_p(b)\varphi_p(c) = \Tr(abc)$ (Corollary~\ref{cor:phi}). Such a map exists because
$\Tr(abc)$ is a symmetric trilinear form over $\F_3$, and every symmetric trilinear form over $\F_3$ is a sum of
cubes (Lemma~\ref{lem:cubes}). Over $\F_{2^m}$ with $m \ge 3$, no map with this property exists. Maps with this
property are trisymmetric multiplication formulae in the sense of Randriambololona and Rousseau
\cite{RandriamRousseau}, who show that the shortest formula for $\F_{81}$ over $\F_3$ has length $9$, the length of
our map.

Third, we construct the codes over $\F_{81}$. We use algebraic geometry codes on the Garcia--Stichtenoth tower,
chosen so that $\sum_l a_l b_l c_l = 0$ for any three code words $a$, $b$, $c$. This identity follows from the
divisor of the differential $dz/(z-1)$, computed by Marques and Quoos \cite{MarquesQuoos}. Deleting some of the
coordinates then creates the logical qutrits, and $\varphi$ gives the qutrit codes. On these codes,
$U^{\otimes N}$, followed by a Pauli correction, acts as $\bar U^{\otimes K}$, with
$\delta_Z \ge 1/54 - 5R/12$ (Theorem~\ref{thm:qutrit}). The codes distill $U|+\rangle$ with constant overhead.
At low rate, decoding is efficient, given bases of Riemann--Roch spaces (Corollary~\ref{cor:distill}).

Finally, we give a variant with $\delta_Z \ge 1/72 - 7R/16$ that can be constructed in polynomial time
(Proposition~\ref{prop:explicit}). The tower is given by explicit equations, and the variant uses weighted
one-point codes, whose Riemann--Roch spaces are the easiest to compute. To correct a constant fraction of errors with the
variant, we need a decoder of the outer code up to half the designed distance, as in
Proposition~\ref{prop:agdecoder}(ii). We also compute examples of the main family and of the variant, up to length
$52479$, and check the properties of the examples by computer (Section~\ref{sec:explicit}). The code and data are available from the author on request.

\paragraph{Related work.} Explicit good codes with transversal $CCZ$ over $\F_{2^{2m}}$ are given in
\cite{Cervia}, codes with checks of sublinear weight in \cite{GolowichGuruswamiFOCS}, and binary codes
with addressable transversal gates in \cite{HVWZ25a,HVWZ25b,LinWuCheng,Meiburg}. Gong, Pattison, Rall and
Wills distill $CS$ and $CCZ$ states with algebraic geometry codes over binary extension fields \cite{GPRW}. For $p \ge 5$,
Guzm\'an-Vega, Jim\'enez-Cervantes and Sarmiento-Rosales \cite{GJS} show that orthogonality
conditions alone do not guarantee a non-Clifford logical gate; for qutrits,
Proposition~\ref{prop:logicalgate} shows that the logical gate is non-Clifford whenever some triple overlap of
logical operators is nonzero.
Lemma~\ref{lem:cubes} is a special case of a theorem of Randriambololona \cite{Randriambololona}, and
Corollary~\ref{cor:phi} is a special case of the existence of trisymmetric multiplication formulae over
$\F_q$ for $q \ge 3$ \cite{RandriamRousseau}. Earlier work on qutrit distillation is reviewed in
Section~\ref{sec:msd}.

\paragraph{Scope and organization.} As in \cite{BravyiHaah,WHY,SanJose}, we assume noiseless Clifford
operations and Pauli measurements. Sections~\ref{sec:bg1} and~\ref{sec:bg2} review the
background. Section~\ref{sec:gate} treats the gate, Section~\ref{sec:trace} the trace map,
Sections~\ref{sec:outer} and~\ref{sec:codes} the codes, and Section~\ref{sec:distill} distillation.
Section~\ref{sec:explicit} constructs explicit codes from the equations of the tower, and
Section~\ref{sec:compare} compares our ternary construction with the binary one.
Appendix~\ref{app:twodivisor} gives a second family of codes, without puncturing.
The companion paper \cite{PaperI} proves the transversal Singleton bound, which limits the rate and distance of
codes with a transversal non-Clifford gate, and constructs codes on the
tower for every degree and every characteristic. From it, we use the construction in
Appendix~\ref{app:twodivisor} and, for comparison, the transversal Singleton bound.

\section{Qutrits, codes and distillation}\label{sec:bg1}

This section and the next review the background that we need, namely qutrit gates, CSS codes, distillation,
componentwise products and algebraic geometry codes. These results are known, and only their presentation
is ours.

\subsection{Qutrits and the Clifford hierarchy}\label{sec:qutrits}

A qutrit has basis $|0\rangle, |1\rangle, |2\rangle$, labeled by the field $\F_3$. Let $\zeta = e^{2\pi i/9}$ and
$\omega = \zeta^3 = e^{2\pi i/3}$, and
\[
  X|j\rangle = |j + 1\rangle, \qquad Z|j\rangle = \omega^j|j\rangle .
\]
For $a, b \in \F_3^N$ write $X(a) = \bigotimes_l X^{a_l}$ and $Z(b) = \bigotimes_l Z^{b_l}$; up to phases these form
the Pauli group \cite{Gottesman1999}, and $X(a)Z(b) = \omega^{-a\cdot b}Z(b)X(a)$. The Clifford group is the normalizer of the Pauli
group, and the \emph{Clifford hierarchy} \cite{GottesmanChuang} is defined by $\mathcal C_1 = $ Paulis and
$\mathcal C_k = \{V : VPV^\dagger \in \mathcal C_{k-1} \text{ for every Pauli } P\}$, so that $\mathcal C_2$ is the
Clifford group. Diagonal gates $|x\rangle \mapsto \omega^{q(x)}|x\rangle$ with $q$ a polynomial of degree at most $2$
are Clifford operators; with $q$ of degree at most $1$ they are Pauli operators. For diagonal gates at
higher levels see \cite{CuiGottesmanKrishna}.

Let $\iota : \F_3 \to \{-1, 0, 1\}$ be the balanced lift. The gate
\[
  U|j\rangle = \zeta^{\iota(j)}|j\rangle, \qquad U = \operatorname{diag}(1, \zeta, \zeta^{-1}),
\]
is the qutrit analogue of the qubit gate $T = \operatorname{diag}(1, e^{i\pi/4})$
\cite{HowardVala}.\footnote{With the standard lift $\F_3 \to \{0, 1, 2\}$ used in \cite{PrakashCyclic},
the same gate becomes $U = \sum_j \zeta^{j^3}|j\rangle\langle j|$, since $2^3 = 8 \equiv -1 \pmod 9$; the
balanced lift makes the exponent linear. The gate $V = \operatorname{diag}(1, \zeta, \zeta^2)$ differs from
$U$ by a diagonal Clifford gate, $V = UD$ with $D = \operatorname{diag}(1, 1, \omega)$, but transversal $V$
also depends on pair overlaps; with $U$ no condition on pairs is needed \cite{PrakashCyclic}.} Like $T$,
which satisfies $T^4 = Z$, it is a root of a Pauli operator, since $U^3 = Z$. It lies in the third level
$\mathcal C_3$ but not in $\mathcal C_2$, since $UXU^\dagger = X\cdot\zeta\operatorname{diag}(1, \omega^2, 1)$ is a Clifford
operator but not a Pauli operator. Together with the Clifford group it is universal
\cite{HowardVala,CampbellAnwarBrowne}. The magic state of $U$ is
\[
  |A\rangle = U|+\rangle, \qquad |+\rangle = 3^{-1/2}\textstyle\sum_j |j\rangle ,
\]
and a Clifford circuit that consumes one copy of $|A\rangle$ applies $U$ to a qutrit. This is state
injection.

\subsection{CSS codes}\label{sec:css}

Recall the CSS construction. Let $W_0 \subseteq H \subseteq \F_3^N$ be linear subspaces. The CSS code $(H, W_0)$ \cite{CalderbankShor,Steane} is spanned by the coset
states
\[
  |c + W_0\rangle = |W_0|^{-1/2}\sum_{a \in W_0}|c + a\rangle, \qquad c \in H,
\]
which depend only on the coset $c + W_0$. It encodes $K = \dim H - \dim W_0$ qutrits. If $g_1, \dots, g_K \in H$
span $H$ modulo $W_0$, the logical basis state $|\bar x\rangle$, $x \in \F_3^K$, is
$|\sum_k x_kg_k + W_0\rangle$. The operators $X(a)$, $a \in W_0$, and $Z(v)$, $v \in H^\perp$, fix every code state
(the stabilizers); $X(h)$, $h \in H$, act as logical $X$-type operators, and $Z(v)$, $v \in W_0^\perp$, as
logical $Z$-type operators, since $Z(v)|c + W_0\rangle = \omega^{v\cdot c}|c + W_0\rangle$. The two distances are
\[
  \dZ = \min\{\wt(v) : v \perp W_0,\ v \not\perp H\}, \qquad \dX = \min\{\wt(h) : h \in H \setminus W_0\}.
\]
A $Z$-type error $Z(e)$ is invisible to the $X$-stabilizers exactly when $e \perp W_0$, and then harmless
exactly when $e \in H^\perp$. Hence $\dZ$ is the least weight of an undetectable harmful $Z$-error. We write
$[[N, K, \dZ]]_3$. For a family of codes, $R = \lim K/N$ is the rate and $\delta_Z = \liminf \dZ/N$ the relative
$Z$-distance. The same definitions make sense over any finite field $\F_q$; we use them for the outer
codes over $\F_{81}$, which are only ever used classically.

\subsection{Transversal diagonal gates}\label{sec:triorth}

For qubits, the gate $T^{\otimes n}$ multiplies a basis state $|v\rangle$, $v \in \F_2^n$, by
$e^{i\pi\wt(v)/4}$, and the weight of a sum of binary vectors is given by inclusion--exclusion,
\begin{equation}\label{eq:weightid}
  \wt\Bigl(\sum_a x_a\Bigr) = \sum_a \wt(x_a) - 2\sum_{a<b}\wt(x_a * x_b) + 4\sum_{a<b<c}\wt(x_a*x_b*x_c) - \cdots,
\end{equation}
where $x * y$ is the componentwise product. Modulo $8$ only the first three sums contribute, so the
phase of $T^{\otimes n}$ on a code word depends on the weights of the rows and on their pair and
triple overlaps. Bravyi and Haah \cite{BravyiHaah} call a binary matrix \emph{triorthogonal} when all
pair and triple overlaps of its rows are even. Transversal $T$, followed by a diagonal Clifford
correction, then implements a logical $T$-type gate. Triorthogonal codes of finite length have been
constructed, classified and decoded in \cite{HaahHastings,NezamiHaah,CampsMorenoTri,JainAlbert,Baldelli,WillsJainSingh}. A code that is merely preserved by transversal
$T$, a \emph{CSS-T} code \cite{RengaswamyClassical,Rengaswamy,CampsMorenoCSST,CampsMorenoTri,JaramilloVelez},
may have a trivial or
Clifford logical gate \cite{Berardini,ReddyKashyap}, and is then useless for distillation.

For qutrits, adding a stabilizer changes the phase of $U^{\otimes N}$ only through triple overlaps,
which leads to the following condition. We state it over any field $\F$ and
with weights $w \in (\F^\times)^N$, since we also use it for outer codes over $\F_{81}$.

\begin{definition}\label{def:G3}
Let $W_0 \subseteq H \subseteq \F^N$. The triple $(H, W_0, w)$ satisfies $(G_3)$ if
\[
  \tau_w(a, b, c) = \sum_{l=1}^N w_l\,a_lb_lc_l = 0 \qquad\text{for all } a \in W_0,\ b, c \in H .
\]
Write $\tau = \tau_{\one}$. The \emph{radical} is $\Rad = \{a \in H : \tau_w(a, b, c) = 0 \text{ for all } b, c \in H\}$, and
\[
  K = \dim H - \dim W_0, \qquad \Ktau = \dim H - \dim\Rad .
\]
\end{definition}

Physically, a diagonal gate preserves a CSS code exactly when it gives every term $|c + a\rangle$ of a
coset state the same phase. Condition $(G_3)$ says that adding a stabilizer $a$
never changes the part of the phase of $U^{\otimes N}$ that comes from triple overlaps. Thus $\tau_w$
descends to a symmetric trilinear form $\bar\tau$ on $H/W_0$, the \emph{logical form},
which is nondegenerate exactly on $H/\Rad$. So $\Ktau$ is the number of logical qutrits on which the
logical form actually depends, and codes with $\Ktau = 0$ are the analogue of CSS-T codes with trivial
logical action. Condition $(G_3)$ is weaker than triorthogonality in the sense of
\cite[Def.~5]{PrakashCyclic}, which also asks for a logical basis in which the logical form is diagonal,
$\bar\tau(e_i, e_j, e_k) = \lambda_i[i = j = k]$, with every $\lambda_i \ne 0$. Our main qutrit codes are triorthogonal in this sense, with every $\lambda_i = 1$. Section~\ref{sec:gate} shows that over $\F_3$, $(G_3)$ is enough for $U$
to act as a logical gate, up to a Pauli correction. Every such code with $\Ktau \ge 1$ and $\dZ \ge 2$ obeys the transversal Singleton
bound \cite{PaperI}
\begin{equation}\label{eq:bound}
  2\Ktau + 3(\dZ - 1) \le N + 1, \qquad\text{so}\qquad 2R + 3\delta_Z \le 1 \text{ along families with } \Ktau/K \to 1.
\end{equation}
For CSS-T codes, Berardini, Caminata and Ravagnani \cite[Thm.~3.9]{BCR} had proved a bound of the same
form, with $K$ in place of $\Ktau$ and the smaller distance $\min(d(H), d(W_0^\perp))$ in place of $\dZ$,
under an additional assumption on the weights of the words of $W_0$.

\subsection{Magic state distillation}\label{sec:msd}

In the protocol of Bravyi and Haah \cite{BravyiHaah}, one prepares $|\bar+\rangle^{\otimes K}$, applies
$T$ transversally by state injection, consuming $N$ noisy magic states, measures the $X$-stabilizers,
and keeps the run only if all outcomes are trivial. A wrong output that passes needs a $Z$-error of
weight at least $\dZ$, so the output error is $O(\varepsilon^{\dZ})$, and recursion gives an overhead
$O(\log^\gamma(1/\varepsilon_{\rm out}))$ with overhead exponent $\gamma = \log(N/K)/\log\dZ$. Hastings and Haah
brought $\gamma$ below $1$ \cite{HastingsHaah}, and Krishna and Tillich towards $0$ \cite{KrishnaTillich}; for qubit codes with transversal $T$, Wills
obtained constant rate with growing distance and $\gamma \to 0$ \cite{Wills}.
Wills, Hsieh and Yamasaki
\cite{WHY} replace postselection by decoding. With asymptotically good codes, one round then turns
$N$ inputs into $K = \Theta(N)$ outputs with error $\mathrm e^{-\Omega(N)}$, which is constant
overhead; San-Jos\'e \cite[Cor.~7.7]{SanJose} does this for binary codes.

Qutrit distillation with codes of finite length goes back to \cite{AnwarCampbellBrowne,CampbellAnwarBrowne};
see \cite{KrishnaTillich,PrakashSaha,SahaPrakash,PrakashCyclic,PrakashRamya,PrakashSM,PrakashGupta} for
later work and \cite{DawkinsHoward,PrakashGolay} for protocols that distill other magic states.

\section{Algebraic tools}\label{sec:bg2}

This section reviews the two coding-theory ingredients of the construction, triorthogonal spaces
with puncturing and algebraic geometry codes.

\subsection{Componentwise products and triorthogonal spaces}\label{sec:products}

For $a, b \in \F_q^n$ let $a * b = (a_1b_1, \dots, a_nb_n)$, and for linear codes $S, T$ let $S * T$ be the span
of all $a * b$. We write $d(C)$ for the minimum distance of a linear code $C$. Following \cite{PrakashCyclic}, a linear code $C \subseteq \F_q^n$ is a \emph{triorthogonal
space} if
\[
  \sum_{j=1}^n c_jc'_jc''_j = 0 \qquad\text{for all } c, c', c'' \in C,
\]
that is, $C * C \subseteq C^\perp$. Then $(H, W_0) = (C, C)$, or any $W_0 \subseteq H \subseteq C$, satisfies $(G_3)$
with unit weights.\footnote{In \cite{PrakashCyclic} the definition is over $\F_p$ and allows weights;
here we need unit weights over $\F_q$.} Triorthogonal spaces are the outer codes used throughout. The word
\emph{triorthogonal} is thus used with three related meanings, for a binary matrix or code in the sense of Bravyi and
Haah, for a qutrit code in the sense of \cite[Def.~5]{PrakashCyclic} (both in Section~\ref{sec:triorth}), and for a
triorthogonal space, which is a classical code over $\F_q$. We also write $P$ both for a place of a function field
and for the number of punctured coordinates; the meaning is always clear from the context.

The simplest examples are Reed--Solomon codes, which were used for distillation by Krishna and
Tillich~\cite{KrishnaTillich}.
\begin{example}[Reed--Solomon codes]\label{ex:rs}
Evaluate polynomials of degree less than $k$ at all $q$ points of $\F_q$. Since
$\sum_{x \in \F_q}x^e = 0$ for $0 \le e \le q - 2$, the code is a triorthogonal space if $3(k - 1) \le q - 2$.
Its dimension is $k$, and its dual is a Reed--Solomon code of distance $k + 1$. Generalized Reed--Solomon
codes on fewer points are triorthogonal spaces with suitable weights $w_l$. In characteristic $3$ every
weight is a cube, $w_l = v_l^3$, so multiplying coordinate $l$ by $v_l$ removes the weights without changing
the parameters.
\end{example}

A triorthogonal space alone gives no useful code. The code $(C, C)$ has no logical qudits, and for any
$W_0 \subseteq H \subseteq C$ the logical form is zero, because $\tau$ vanishes on all of $C$. Krishna and
Tillich \cite{KrishnaTillich} obtained a nonzero, in fact diagonal, logical form by \emph{puncturing},
and Golowich--Guruswami \cite{GolowichGuruswami} and San-Jos\'e \cite{SanJose} use the same step; for a
single coordinate it is \cite[Lemma~10]{PrakashCyclic}.

For $q = 3$ there is a physical picture. On a triorthogonal space $C$ the phase of $U^{\otimes n}$ is
linear, so $U^{\otimes n}$ acts on $C$ as a Pauli operator. Hence, up to a Pauli operator, $U$ on the
kept coordinates has the same effect as $U^{-1}$ on the deleted ones. Puncturing makes the values on the
$P$ deleted coordinates the logical qutrits, so the logical gate is $(\bar U^{-1})^{\otimes P}$. In the
lemma this appears as the sign of the logical form.

\begin{lemma}[Puncturing]\label{lem:puncture}
Let $C \subseteq \F_q^n$ be a triorthogonal space, and let $P$ be smaller than both $d(C)$ and
$d(C^\perp)$. Then there are $h_1, \dots, h_P \in C$ such that $h_j$ agrees with the $j$-th unit vector on the first $P$ coordinates.
Let $\pi$ delete the first $P$ coordinates, and put
\[
  C_0 = \{c \in C : c_1 = \dots = c_P = 0\}, \qquad W_0 = \pi(C_0), \qquad H = \pi(C) .
\]
Then $(H, W_0)$ satisfies $(G_3)$ with unit weights, the vectors $\pi(h_1), \dots, \pi(h_P)$ form a basis
of $H$ modulo $W_0$, and
\[
  \tau\bigl(\pi(h_j), \pi(h_{j'}), \pi(h_{j''})\bigr) = -[j = j' = j''], \qquad
  \dZ \ge d(C^\perp) - P, \qquad \dX \ge d(C) - P .
\]
\end{lemma}
\begin{proof}
A linear dependence among $P$ columns of a generator matrix of $C$ would give a nonzero word of
$C^\perp$ of weight at most $P$. Since $P < d(C^\perp)$, there is none, so the restriction of $C$ to the
first $P$ coordinates is onto, which gives the $h_j$. Every $c \in C$ can then be written uniquely as
\begin{equation}\label{eq:cdecomp}
  c = \sum_{j \le P} c_j h_j + c_0, \qquad c_0 \in C_0 ,
\end{equation}
since $c - \sum_j c_jh_j$ vanishes on the first $P$ coordinates. Hence $H$ is spanned by $W_0$ and the
$\pi(h_j)$. Since $P < d(C)$, no nonzero word of $C$ is supported on the first $P$ coordinates, so $\pi$ is
injective on $C$. If $\sum_j \lambda_j\pi(h_j) \in W_0$, injectivity gives $\sum_j\lambda_jh_j \in C_0$, and
looking at the first $P$ coordinates gives $\lambda_j = 0$. So the $\pi(h_j)$ are independent modulo $W_0$.

For $c, c', c'' \in C$, triorthogonality of $C$ gives
\[
  \tau\bigl(\pi(c), \pi(c'), \pi(c'')\bigr) = -\sum_{i \le P} c_ic'_ic''_i .
\]
The right-hand side vanishes when $c \in C_0$, which is $(G_3)$, and equals $-[j = j' = j'']$ when
$c = h_j$, $c' = h_{j'}$, $c'' = h_{j''}$.

For the $Z$-distance, let $v \perp W_0$ with $v \not\perp H$, and extend $v$ to $u \in \F_q^n$ by
$u_i = -v\cdot\pi(h_i)$ for $i \le P$. For $c \in C$ written as in \eqref{eq:cdecomp},
\[
  u \cdot c = \sum_{i \le P} u_ic_i + v \cdot \pi(c)
  = -\sum_i c_i\, v\cdot\pi(h_i) + \sum_i c_i\, v\cdot\pi(h_i) + v\cdot\pi(c_0) = 0 ,
\]
because $v \perp W_0$. So $u$ is a nonzero word of $C^\perp$, and $\wt(v) \ge \wt(u) - P \ge d(C^\perp) - P$.
Finally, an element of $H \setminus W_0$ is $\pi(c)$ with $c \in C \setminus C_0$, so $c \ne 0$, and
$\wt(\pi(c)) \ge d(C) - P$.
\end{proof}

Reed--Solomon codes have length at most $q + 1$. To keep the alphabet fixed as the length grows, we
use algebraic geometry codes instead.

\subsection{Algebraic geometry codes}\label{sec:ag}

Algebraic geometry codes are Reed--Solomon codes with the line replaced by a curve. We recall the
facts that we need below, emphasizing the geometric picture; the standard reference is
\cite{Stichtenoth}, gentle introductions are \cite{Walker,HvLP98}, and \cite{TVN07,NiederreiterXing}
treat curves with many points. The surveys \cite{CouvreurRandriambololona,Couvreur21} emphasize
componentwise products, which is the aspect relevant here.

A Reed--Solomon code evaluates the polynomials of degree at most $k - 1$ at $n$ points of the line
$\F_q$. It has two good properties. These polynomials form a space of dimension $k$, and a nonzero one
has at most $k - 1$ zeros, so the minimum distance is at least $n - k + 1$. Its weakness is that the line
has only $q$ points, or $q + 1$ with the point at infinity, so the length is bounded by the alphabet size.
A curve over $\F_q$ can have many more rational points. On a curve, functions with at most $m$ poles at
prescribed places play the role of polynomials of degree at most $m$, and both properties continue to
hold, up to a correction measured by the genus\footnote{Informally, for a curve over the complex numbers, the number of handles of the
corresponding Riemann surface; in general, the integer $g$ in the Riemann--Roch theorem below.} of the curve.

Let $\mathcal F/\F_q$ be a function field of genus $g$, that is, the field of rational functions on a curve of genus
$g$ over $\F_q$. Let $P_1, \dots, P_n$ be distinct rational places
(points with coordinates in $\F_q$), and write $D = P_1 + \dots + P_n$. A \emph{divisor} is a formal integer
combination of places. The \emph{support} of a divisor is the set of places with nonzero coefficient. The
\emph{degree} of a divisor is the sum of the coefficients, where the coefficient of a place that is not rational is
multiplied by the degree of the place. We write $G \le G'$ if every coefficient of $G' - G$ is nonnegative. A nonzero
function $f$ has a divisor $(f)$, which records its zeros with positive multiplicities and its poles with
negative multiplicities. For a divisor $G$ whose support avoids the $P_i$, the
Riemann--Roch space
\[
  \mathcal L(G) = \{f : (f) + G \ge 0\} \cup \{0\}
\]
consists of the functions whose poles are bounded by $G$, and the algebraic geometry code is
\[
  \CL(D, G) = \{(f(P_1), \dots, f(P_n)) : f \in \mathcal L(G)\} .
\]
For the projective line, $\mathcal L(m\infty)$ is exactly the space of polynomials of degree at most $m$.

A nonzero function on a curve has as many zeros as poles, counted
with multiplicity, because the divisor of a function has degree $0$. A nonzero $f \in \mathcal L(G)$
has at most $\deg G$ poles, hence at most $\deg G$ zeros among the $P_i$, so $\CL(D, G)$ has minimum
distance at least $n - \deg G$. The
dimension is where the genus enters. By the Riemann--Roch theorem,
$\dim\mathcal L(G) \ge \deg G + 1 - g$, with equality when $\deg G > 2g - 2$. One may think of $g$ as
the number of degrees of freedom lost relative to the line. For instance, on an elliptic curve
($g = 1$) there is no function with a single simple pole, so $\mathcal L(P)$ contains only the
constants and has dimension $1$ instead of $2$. Altogether, if $2g - 2 < \deg G < n$, the code has
dimension $\deg G + 1 - g$ and minimum distance at least $n - \deg G$, so
$k + d \ge n + 1 - g$. A Reed--Solomon code meets the Singleton bound, and an algebraic geometry
code falls short of it by at most $g$, which is the loss incurred by long codes over a small field.

Products of code words are evaluations of products of functions,
and poles add, so $\CL(D, G) * \CL(D, G') \subseteq \CL(D, G + G')$. Duality is described by
differentials. As in complex analysis, a differential $\eta$ has zeros, poles and residues, and hence a divisor
$(\eta)$, which has degree $2g - 2$. Suppose that $\eta$ has a simple pole and residue
$1$ at each $P_i$, and put $\Delta = D + (\eta)$. Then the dual is again an evaluation code
\cite[Prop.~2.2.10]{Stichtenoth},
\[
  \CL(D, G)^\perp = \CL(D, \Delta - G), \qquad \deg \Delta = n + 2g - 2 .
\]
The reason is the residue theorem, which says that the residues of any differential sum to zero.
For $f \in \mathcal L(G)$ and $f' \in \mathcal L(\Delta - G)$, the differential $ff'\eta$ has at most simple
poles, at the $P_i$, with residues $f(P_i)f'(P_i)$, so $\sum_i f(P_i)f'(P_i) = 0$. In particular, the
dual distance of $\CL(D, G)$ is at least $n - \deg(\Delta - G) = \deg G - 2g + 2$.

The residue argument with three functions in place of two gives triorthogonal spaces. Since the square of $\CL(D, G)$
lies in $\CL(D, 2G)$, we have
\[
  3G \le \Delta \quad\Longrightarrow\quad \CL(D, G) * \CL(D, G) \subseteq \CL(D, G)^\perp ,
\]
that is, $\CL(D, G)$ is a triorthogonal space. On the line this is Example~\ref{ex:rs}. The differential
$\eta = -dx/(x^q - x)$ has residue $1$ at every $a \in \F_q$, and $\Delta = (q - 2)\infty$, so
$G = (k - 1)\infty$ works exactly when $3(k - 1) \le q - 2$. The identity
$\sum_{x \in \F_q} x^e = 0$ used there is the residue theorem on the line. In general $3G \le \Delta$ needs
$3\deg G \le n + 2g - 2$, and the guaranteed dual distance $\deg G - 2g + 2$ is then at most
$(n - 4g + 4)/3$. A family with linear dual distance therefore needs curves with $n/g > 4$.

How large can $n/g$ be? A curve of genus $g$ over $\F_q$ has at
most $q + 1 + 2g\sqrt q$ rational points (the Hasse--Weil bound), so for fixed $q$, many points force
a large genus. Asymptotically the ratio is bounded by the Drinfeld--Vl\u{a}du\c{t} bound
\cite{DV}, $\limsup n/g \le \sqrt q - 1$, which rules out $q \le 25$.

Over $q = \ell^2$ the Garcia--Stichtenoth tower \cite{GS96} attains this bound, with $n/g \to \ell - 1$;
\cite[Section~5.3]{PaperI} explains why this is true. The smallest
power of $3$ with $\ell - 1 > 4$ is $\ell = 9$, so the outer codes live over $\F_{81}$. The
Drinfeld--Vl\u{a}du\c{t} bound does not exclude $q = 27$ ($\sqrt{27} - 1 \approx 4.2 > 4$), but no family
of curves over $\F_{27}$ with the required ratio is known to us.

\section{The transversal gate \texorpdfstring{$U$}{U}}\label{sec:gate}

When does $U^{\otimes N}$ preserve the code space of a qutrit CSS code, and how does the gate act on
the code space? In this section, we show that $U^{\otimes N}$ preserves the code space, up to a Pauli correction, whenever $(G_3)$ holds, and the
logical gate is then a cubic phase determined by the logical form $\bar\tau$.

Over $\F_3$ the weights in $(G_3)$ are $\pm 1$. Since $w_l^3 = w_l$, replacing $(H, W_0)$ by
$(w*H, w*W_0)$ gives a code with unit weights and the same parameters. Physically, this relabels the
basis of qutrit $l$ by $j \mapsto -j$, which conjugates $U$ to $U^{-1}$. We therefore assume unit
weights throughout this section.

For $c \in \F_3^N$ we have $U^{\otimes N}|c\rangle = \zeta^{f(c)}|c\rangle$,
where
\[
  f(c) = \sum_l \iota(c_l) \in \mathbb Z/9 .
\]
For $y \in \F_3$ we write $3y$ for the element $3\iota(y)$ of $\mathbb Z/9$; the map $y \mapsto 3y$ is well
defined and additive. The function $f$ is not linear, but the next lemma shows that it fails to be linear only through
triple overlaps. It is the qutrit counterpart of the qubit identity \eqref{eq:weightid}, without the
term in pair overlaps.

\begin{lemma}\label{lem:cube}
For $b, c \in \F_3^N$,
\[
  f(b + c) = f(b) + f(c) + 3\bigl(\tau(b,b,c) + \tau(b,c,c)\bigr) \quad\text{in } \mathbb Z/9 .
\]
Moreover $f(c) \equiv \tau(c,c,c) \pmod 3$.
\end{lemma}
\begin{proof}
It suffices to consider one coordinate. For $x, y \in \F_3$ the integer $\iota(x) + \iota(y)$ lies
between $-2$ and $2$ and is congruent to $\iota(x + y)$ modulo $3$. So the two agree except for a \emph{carry}
$\iota(x) + \iota(y) - \iota(x + y)$, which equals $3$ when $x = y = 1$ (as $1 + 1 = -1$ in $\F_3$),
$-3$ when $x = y = -1$, and $0$ otherwise. Checking the
nine pairs, this difference is $-3(x^2y + xy^2)$ in $\mathbb Z/9$ in every case; for instance $x = y = 1$
gives $-3 \cdot 2 = -6 = 3$. Summing over the coordinates gives the identity, since
$\sum_l (b_l^2c_l + b_lc_l^2) = \tau(b,b,c) + \tau(b,c,c)$. Finally,
$f(c) \equiv \sum_l c_l = \sum_l c_l^3 = \tau(c,c,c) \pmod 3$, because $x^3 = x$ in $\F_3$.
\end{proof}

A diagonal operator maps the code state $|c + W_0\rangle$ to a vector
supported on the coset $c + W_0$, and code states of different cosets have disjoint supports. So a
diagonal operator preserves the code space exactly when its phase is constant on every coset of $W_0$
in $H$. For the operator $Z(z)U^{\otimes N}$ the phase is $\zeta^{F}$ with
\[
  F(c) = f(c) + 3\,z\cdot c .
\]

\begin{proposition}\label{prop:qutritgate}
Let $W_0 \subseteq H \subseteq \F_3^N$ satisfy $(G_3)$. Then $f$ restricted to $W_0$ is of the form $3L$ for
a linear form $L$ on $W_0$, and for every $z \in \F_3^N$ with $z\cdot a = -L(a)$ for $a \in W_0$, the operator
$Z(z)U^{\otimes N}$ preserves the code space of $(H, W_0)$ and acts on it by
$|c + W_0\rangle \mapsto \zeta^{F(c)}|c + W_0\rangle$.
\end{proposition}
\begin{proof}
For $a, a' \in W_0$, Lemma~\ref{lem:cube} and $(G_3)$ give
$f(a + a') = f(a) + f(a')$ and $f(a) \equiv \tau(a,a,a) = 0 \pmod 3$. So $f|_{W_0}$ is an additive map into
$3\mathbb Z/9 \cong \F_3$, which we write as $3L$. A vector $z$ with $z \cdot a = -L(a)$ on $W_0$ exists,
since every linear form on $W_0$ extends to $\F_3^N$. For $c \in H$ and $a \in W_0$, Lemma~\ref{lem:cube} and
$(G_3)$ give $f(c + a) = f(c) + f(a)$, hence $F(c + a) = F(c) + 3L(a) + 3z\cdot a = F(c)$. So $F$ is
constant on cosets.
\end{proof}

Suppose $(G_3)$ holds, and choose $z$ as in
Proposition~\ref{prop:qutritgate}. Then $F$ is a function on $H/W_0$, and since $z\cdot c$ is linear,
Lemma~\ref{lem:cube} becomes
\begin{equation}\label{eq:Fcocycle}
  F(x + y) = F(x) + F(y) + 3\bigl(\bar\tau(x,x,y) + \bar\tau(x,y,y)\bigr), \qquad x, y \in H/W_0 .
\end{equation}
So the logical gate is controlled by the logical form $\bar\tau$, and in particular by its radical. For $p > 3$, \cite{PaperI} proves the analogue of the following statement, with the identity in place of the Pauli operator.

\begin{proposition}\label{prop:logicalgate}
In the situation above, write $H/W_0 = \mathcal R \oplus S$ with $\mathcal R = \Rad/W_0$ and $\dim S = \Ktau$. With respect
to the corresponding decomposition of the logical qutrits, the logical gate factorizes as a $Z$-type Pauli operator on
those of $\mathcal R$ times a diagonal gate $D_S$ on the $\Ktau$ qutrits of $S$. The gate $D_S$ lies in the third
level of the Clifford hierarchy, and $D_S\bar X(s)D_S^\dagger$ is not a Pauli operator for any nonzero
$s \in S$. We then say that $D_S$ is \emph{non-Clifford in every direction}. In particular, the logical gate is a
Clifford operator if and only if $\Ktau = 0$.
\end{proposition}
\begin{proof}
Since $\bar\tau$ vanishes as soon as one argument lies in $\mathcal R$, \eqref{eq:Fcocycle} gives
$F(r + s) = F(r) + F(s)$ for $r \in \mathcal R$, $s \in S$, so the gate factorizes. On $\mathcal R$, $F$ is additive by
\eqref{eq:Fcocycle}, and $F(r) \equiv \bar\tau(r,r,r) = 0 \pmod 3$ by Lemma~\ref{lem:cube}. So $F|_{\mathcal R}$ is
an additive map into $3\mathbb Z/9$, and $\zeta^{F|_{\mathcal R}}$ is a $Z$-type Pauli operator.

On $S$, label logical basis states by $x \in S$. For nonzero $s \in S$, \eqref{eq:Fcocycle} gives
\[
  D_S\bar X(s)D_S^\dagger|x\rangle = \zeta^{F(x+s) - F(x)}|x + s\rangle
  = \bar X(s)\,\zeta^{F(s)}\,\omega^{q_s(x)}|x\rangle,
\]
where $q_s(x) = \bar\tau(x,x,s) + \bar\tau(x,s,s)$.
Since $q_s$ is a polynomial of degree at most $2$, this is a Clifford operator, so $D_S$ lies in the third
level. Since $s \notin \mathcal R$, there are $s_1, s_2 \in S$ with $\bar\tau(s, s_1, s_2) \ne 0$. So the quadratic
part $x \mapsto \bar\tau(x,x,s)$ of $q_s$ has a nonzero polar form, $q_s$ is not affine, and
$D_S\bar X(s)D_S^\dagger$ is not a Pauli operator. When $\Ktau = 0$ the logical gate is a Pauli operator.
\end{proof}

Concretely, choose a basis $e_1, \dots, e_K$ of $H/W_0$ and put $t_{ijk} = \bar\tau(e_i, e_j, e_k)$. Applying
\eqref{eq:Fcocycle} one basis vector at a time gives
\begin{equation}\label{eq:phasepoly}
  F\Bigl(\sum_i x_ie_i\Bigr) = \sum_i F(x_ie_i)
  + 3\Bigl(\sum_{i \ne j} t_{iij}\,x_i^2x_j - \sum_{i<j<k} t_{ijk}\,x_ix_jx_k\Bigr) .
\end{equation}
So the logical gate is a product of single-qutrit gates, two-qutrit gates $\omega^{x_i^2x_j}$, and
powers of the three-qutrit gate $CCZ$, $\omega^{x_ix_jx_k}$, with exponents given by the coefficients
$t_{ijk}$ of the logical form. By Lemma~\ref{lem:cube} and \eqref{eq:Fcocycle}, the gate on qutrit $i$
is $U^{\sigma_i}$ with $\sigma_i \equiv t_{iii} \pmod 3$; up to a power of $Z$, it is $U$, $U^{-1}$ or the
identity according as $t_{iii} = 1$, $-1$ or $0$. When the logical form is diagonal, only the
single-qutrit gates remain.

\begin{remark}[Cubic phase gates in characteristic $3$]\label{rem:gg}
The single-qudit gate of \cite[Def.~2.8]{GolowichGuruswami} is, for $q = p^r$ and $a \in \F_q$, the gate
$\sum_{j \in \F_q} e^{2\pi i \Tr(aj^3)/p}|j\rangle\langle j|$ on $\mathbb C^q$. For $p \ge 5$ it is non-Clifford
whenever $a \ne 0$. For $p = 3$ it is a Pauli operator: $a = b^3$ for a unique $b \in \F_q$, and
$\Tr(aj^3) = \Tr((bj)^3) = \Tr(bj)$ is linear in $j$. Theorem~6.1 of \cite{GolowichGuruswami} is stated for every
$q \ge 5$, which includes $q = 9, 27, \dots$; for these $q$ the transversal gates $\bigotimes_l U_q^{b_l}$ that it
provides are therefore Pauli operators, and a gate with phases of order $9$, such as $U$, is needed instead.
This concerns only characteristic $3$. The results of \cite{GolowichGuruswami} for $p \ge 5$, and their
$CCZ$ gates in every characteristic, are unaffected.
\end{remark}

\section{A cubic trace map}\label{sec:trace}

How can a code over $\F_{81}$ be turned into a qutrit code without losing $(G_3)$? Each outer symbol is
replaced by a block of $s$ qutrits through an $\F_3$-linear injective map $\varphi : \F_q \to \F_3^s$, and a
code $C$ over $\F_q$ is replaced by $\Phi(C) = \{(\varphi(c_1), \dots, \varphi(c_n)) : c \in C\}$. For a gate
condition on overlaps of the qutrit code to follow from a product condition on $C$, the map must turn
products of field elements into overlaps of blocks. San-Jos\'e \cite[Lemma~4.2]{SanJose} shows that if
\[
  \sum_{p=1}^s \varphi_p(a)\varphi_p(b)\varphi_p(c) = \Tr\bigl(Q(a, b, c)\bigr)
\]
with $Q$ homogeneous of degree $\mu$, and $C^{*(\mu-1)} \subseteq C^\perp$, then the triple overlaps of
$\Phi(C)$ vanish. The outer condition becomes harder as $\mu$ grows. For
$\mu = 3$ it says that $C$ is a triorthogonal space, and for $\mu = 4$ it says that products of four code
words sum to zero.

Over $\F_{2^m}$ with $m \ge 3$, the fields that the binary construction needs, the natural choice $Q = abc$ is
impossible. Binary overlaps satisfy
\[
  \sum_p\varphi_p(a)^2\varphi_p(b) = \sum_p\varphi_p(a)\varphi_p(b)^2 ,
\]
because $x^2 = x$ for bits, whereas $\Tr(a^2b)$ and $\Tr(ab^2)$ differ in general \cite[Section~4]{SanJose}.
San-Jos\'e therefore uses $Q = abc(a + b + c)$, of degree $\mu = 4$, together with a second identity
$\varphi(a)\cdot\varphi(b) = \Tr(ab)$ for the pair overlaps. Over $\F_3$ there is no such obstruction, and
in this section we construct a map with $Q = abc$ itself, using a simple fact about symmetric trilinear
forms over $\F_3$. Maps of this kind are a single-block counterpart of the multiplication-friendly
embeddings that Golowich--Guruswami and Nguyen use for gates across several blocks
\cite{GolowichGuruswami,Nguyen}. Such embeddings, and their versions of higher degree, come from
arithmetic secret sharing and multiparty computation \cite{CCCX09,CCXY18,EHLXY23}.

\begin{lemma}\label{lem:cubes}
Every symmetric trilinear form $T$ on $\F_3^m$ is a sum of at most $(3^m - 1)/2$ cubes of linear forms:
$T(x,y,z) = \sum_{p} \lambda_p(x)\lambda_p(y)\lambda_p(z)$.
\end{lemma}
\begin{proof}
Let $V = \F_3^m \setminus \{0\}$, and for $v \in V$ put $\lambda_v(x) = v\cdot x$. A symmetric trilinear form $T$
is determined by its coefficients $T(e_i, e_j, e_k)$ with $i \le j \le k$, and the coefficients of
$\lambda_v^{\otimes 3}$ are $v_iv_jv_k$. Consider the linear map that sends a vector $(c_v)_{v \in V}$ to
$\sum_v c_v\lambda_v^{\otimes 3}$. Its matrix has rows indexed by the triples $i \le j \le k$, columns indexed
by $v$, and entries $v_iv_jv_k$. So the map is onto the symmetric trilinear forms if and only if its rows
are linearly independent, that is, if and only if the functions $v \mapsto v_iv_jv_k$ with $i \le j \le k$
are linearly independent on $V$.

Since $x^3 = x$ in $\F_3$, these functions reduce to the monomials $v_i$, $v_i^2v_j$ with
$i \ne j$, and $v_iv_jv_k$ with distinct indices. These are distinct reduced monomials, and therefore
linearly independent as functions on $\F_3^m$; note also that none of them is constant. They remain
independent on $V$. Indeed, a combination $g$ of them that vanishes on $V$ is a multiple of the indicator
function of $0$, which is $\prod_i(1 - v_i^2)$. This polynomial has constant term $1$, while $g$ has none,
so $g = 0$. Hence every symmetric trilinear form is a sum of multiples of cubes $\lambda_v^{\otimes 3}$.
Finally, a multiple $c\lambda_v^{\otimes 3}$ with $c \in \F_3$ is $0$, $\lambda_v^{\otimes 3}$ or
$\lambda_{-v}^{\otimes 3}$, since $\lambda_{-v}^{\otimes 3} = -\lambda_v^{\otimes 3}$. Collecting terms, each pair
$\pm v$ contributes at most one cube, which gives at most $(3^m - 1)/2$ cubes.
\end{proof}
The lemma is a special case of a theorem of Randriambololona \cite[Thm.~A.7]{Randriambololona}. It
characterizes the symmetric $t$-linear forms over $\F_q$ that are linear combinations of $t$-th powers of
linear forms by a Frobenius exchange condition, which holds automatically when $t \le q$; here
$t = 3 = q$. Over $\F_2$ the condition is not automatic, and for $\Tr(abc)$ on $\F_{2^m}$ it fails when
$m \ge 3$ \cite[Prop.~A.14]{Randriambololona}, which is the obstruction described above.

Lemma~\ref{lem:cubes} also has a circuit meaning. A CSS encoder places linear functions $\lambda_p(x)$ of
the logical data $x \in \F_3^m$ on the physical qutrits, and transversal $U$ then multiplies by
$\zeta^{\sum_p\iota(\lambda_p(x))}$; by Lemma~\ref{lem:cube}, the logical form of this phase is
$\sum_p \lambda_p^{\otimes 3}$. So the lemma says that every symmetric trilinear form on $\F_3^m$ is the
logical form of $U$ gates applied to at most $(3^m - 1)/2$ linear combinations of $m$ qutrits. For
qubits, the same phase-polynomial viewpoint connects distillation with gate synthesis
\cite{CampbellHoward}.

We will repeatedly use the following standard facts about the trace $\Tr = \Tr_{\F_q/\F_3}$, which is a
nonzero $\F_3$-linear map $\F_q \to \F_3$.

\begin{lemma}[Trace duality]\label{lem:trace}
Let $q = 3^m$.
\begin{enumerate}
\item[\textup{(i)}] If $x \in \F_q$ and $\Tr(\beta x) = 0$ for all $\beta \in \F_q$, then $x = 0$.
\item[\textup{(ii)}] If $V \subseteq \F_q^N$ is an $\F_q$-linear subspace and $u \in \F_q^N$ satisfies
$\Tr(u \cdot a) = 0$ for all $a \in V$, then $u \perp V$.
\item[\textup{(iii)}] Every $\F_3$-linear form on $\F_q$ is $a \mapsto \Tr(xa)$ for a unique $x \in \F_q$.
\end{enumerate}
\end{lemma}
\begin{proof}
(i) If $x \ne 0$, then $\beta x$ runs over all of $\F_q$, and the trace is not identically zero.
(ii) For $a \in V$ and $\beta \in \F_q$ we have $\beta a \in V$, so $\Tr(\beta\,(u\cdot a)) = 0$ for all
$\beta$, and $u \cdot a = 0$ by (i). (iii) The map $x \mapsto \Tr(x\,\cdot\,)$ from $\F_q$ to its $\F_3$-dual is
$\F_3$-linear and injective by (i), and both spaces have dimension $m$.
\end{proof}

\begin{corollary}\label{cor:phi}
Let $q = 3^m$ and $\Tr = \Tr_{\F_q/\F_3}$. There is an injective $\F_3$-linear map
$\varphi : \F_q \to \F_3^s$, $s \le (3^m-1)/2$, with
\begin{equation}\label{eq:traceid}
  \sum_{p=1}^s \varphi_p(a)\varphi_p(b)\varphi_p(c) = \Tr(abc) \qquad\text{for all } a, b, c \in \F_q .
\end{equation}
\end{corollary}
\begin{proof}
View $\F_q$ as an $m$-dimensional space over $\F_3$, and apply Lemma~\ref{lem:cubes} to the symmetric
trilinear form $(a, b, c) \mapsto \Tr(abc)$. The linear forms $\lambda_p$ of the lemma are the coordinates
$\varphi_p$. For injectivity, suppose that $\varphi(a) = 0$. Then \eqref{eq:traceid} with $c = 1$ gives
$\Tr(ab) = 0$ for all $b \in \F_q$, so $a = 0$ by Lemma~\ref{lem:trace}(i).
\end{proof}

For each $y \in \F_3^s$ the map $a \mapsto y\cdot\varphi(a)$ is an $\F_3$-linear form on $\F_q$, so by
Lemma~\ref{lem:trace}(iii) there is a unique $\F_3$-linear map $\rho : \F_3^s \to \F_q$, the
\emph{adjoint} of $\varphi$, with
\begin{equation}\label{eq:adjoint}
  y \cdot \varphi(a) = \Tr(\rho(y)\,a) \qquad\text{for all } a \in \F_q,\ y \in \F_3^s .
\end{equation}

For $m = 4$,
Lemma~\ref{lem:cubes} allows $s \le 40$, but much shorter maps exist, and we use the following. Let
$\F_{81} = \F_3[\theta]/(\theta^4 + \theta^3 + \theta^2 + 1)$, and let $\varphi(a) = (a_0,a_1,a_2,a_3)\,M$ for
$a = \sum_i a_i\theta^i$, with
\begin{equation}\label{eq:phi81}
  M = \begin{pmatrix}
  0&0&0&0&0&2&2&1&2\\
  0&0&0&1&2&0&2&2&1\\
  0&2&1&0&0&1&0&0&1\\
  2&0&2&1&1&0&0&0&2
  \end{pmatrix}.
\end{equation}
Its image has minimum distance $d_{\rm in} = 4$, and it satisfies \eqref{eq:traceid}. To check the
identity by hand, note that both sides are $\F_3$-trilinear, so it suffices to check the $20$ triples $(\theta^i, \theta^j, \theta^k)$ with $0 \le i \le j \le k \le 3$. For these, the
left-hand side is $\sum_p M_{ip}M_{jp}M_{kp}$ and the right-hand side is $\Tr(\theta^{i+j+k})$, where
\begin{equation}\label{eq:tracevalues}
  \bigl(\Tr(\theta^e)\bigr)_{e = 0,\dots,9} = (1, -1, -1, -1, 1, 1, -1, 1, -1, -1).
\end{equation}
Maps satisfying \eqref{eq:traceid} are studied by Randriambololona and Rousseau
\cite{RandriamRousseau}. Writing $\varphi_p(a) = \Tr(\alpha_pa)$, the identity \eqref{eq:traceid} is equivalent,
by Lemma~\ref{lem:trace}, to $ab = \sum_p \varphi_p(a)\varphi_p(b)\,\alpha_p$, which is a trisymmetric
multiplication formula of length $s$ for $\F_q$ over $\F_3$ in their sense, with every coefficient equal to $1$;
over $\F_3$ a coefficient $-1$ can be absorbed by replacing $\varphi_p$ with $-\varphi_p$. They show that such
formulae exist for every extension of $\F_q$ when $q \ge 3$, that their minimal lengths for $\F_9$, $\F_{27}$ and $\F_{81}$
over $\F_3$ are $3$, $6$ and $9$, and they give an explicit formula of length $9$ for $\F_{81}$. So the map
\eqref{eq:phi81} has the shortest possible length, as do the maps of length $3$ and $6$ used in
Section~\ref{sec:codes}. We also confirmed by an exhaustive search that $\Tr(abc)$ on $\F_{81}$ is not a sum of
$8$ or fewer cubes of $\F_3$-linear forms.

\begin{proposition}[Trace reduction]\label{prop:reduction}
Let $q = 3^m$, $\varphi$ as in Corollary~\ref{cor:phi}, and $\Phi : \F_q^N \to \F_3^{sN}$ the map that
applies $\varphi$ to every coordinate. Let $W_0 \subseteq H \subseteq \F_q^N$ be $\F_q$-linear and satisfy
$(G_3)$ with unit weights, with parameters $N, K, \dZ, \dX$ over $\F_q$. Then
$(\Phi(H), \Phi(W_0))$ satisfies $(G_3)$ over $\F_3$ with unit weights, the induced logical form is
$\Tr\bar\tau$, and
\[
  N' = sN, \qquad K' = mK, \qquad \dZ' \ge \dZ, \qquad \dX' \ge d_{\rm in}\,\dX .
\]
For every $\F_3$-space $H''$ with $\Phi(W_0) \subseteq H'' \subseteq \Phi(H)$ the code
$(H'', \Phi(W_0))$ also satisfies $(G_3)$, with $Z$-distance at least $\dZ$ and $X$-distance at least
$d_{\rm in}\dX$.
\end{proposition}
\begin{proof}
Since $\Phi$ is $\F_3$-linear and injective, $\dim_{\F_3}\Phi(V) = m\dim_{\F_q}V$ for every $\F_q$-subspace $V$,
which gives $N'$ and $K'$. Applying \eqref{eq:traceid} coordinatewise,
\[
  \tau(\Phi a, \Phi b, \Phi c) = \sum_j \Tr(a_jb_jc_j) = \Tr\tau(a,b,c) \qquad\text{for all } a, b, c \in \F_q^N .
\]
This gives $(G_3)$ for $(\Phi(H), \Phi(W_0))$, and shows that the induced logical form is $\Tr\bar\tau$. Since
$H'' \subseteq \Phi(H)$, $(G_3)$ also holds for $(H'', \Phi(W_0))$ whenever $\Phi(W_0) \subseteq H'' \subseteq \Phi(H)$.

For the $Z$-distance, let $v = (v_j) \in (\F_3^s)^N$ be orthogonal to $\Phi(W_0)$ but not to $H''$, and put
$u_j = \rho(v_j)$. By \eqref{eq:adjoint}, $v\cdot\Phi(c) = \Tr(u\cdot c)$ for every $c \in \F_q^N$. So
$\Tr(u \cdot a) = 0$ for all $a \in W_0$, and $u \perp W_0$ by Lemma~\ref{lem:trace}(ii), since $W_0$ is
$\F_q$-linear. On the other hand, $v \not\perp H''$ gives $v \not\perp \Phi(H)$, hence $u \not\perp H$. Since
$u_j \ne 0$ only if $v_j \ne 0$, we conclude that $\wt(v) \ge |\{j : v_j \ne 0\}| \ge \wt(u) \ge \dZ$.

Finally, an element of $H'' \setminus \Phi(W_0)$ is $\Phi(h)$ with $h \in H \setminus W_0$. It has at least $\dX$
nonzero coordinates, each of which is mapped to a vector of weight at least $d_{\rm in}$. Taking
$H'' = \Phi(H)$ gives the stated parameters of $(\Phi(H), \Phi(W_0))$.
\end{proof}

Finally, we choose the logical qutrits. By Proposition~\ref{prop:reduction}, the code
$(\Phi(H), \Phi(W_0))$ has the logical form $\Tr\bar\tau$. Even when $\bar\tau$ is diagonal over $\F_{81}$, the form $\Tr\bar\tau$
couples the four logical qutrits that come from the same symbol of $\F_{81}$. To obtain a diagonal form, we keep only
some of these qutrits, which is why Proposition~\ref{prop:reduction} allows a smaller space $H''$. Following
\cite{SanJose}, a set $\{u_1, \dots, u_r\} \subseteq \F_q$ is a
\emph{compatible set} if $\Tr(u_au_{a'}u_{a''})$ is nonzero for $a = a' = a''$ and zero otherwise.

\begin{lemma}[A compatible pair]\label{lem:compatible}
In $\F_{81} = \F_3[\theta]/(\theta^4 + \theta^3 + \theta^2 + 1)$, the elements $u_1 = \theta$ and
$u_2 = 1 + 2\theta$ satisfy $\Tr(u_au_{a'}u_{a''}) = -[a = a' = a'']$ for $a, a', a'' \in \{1, 2\}$.
\end{lemma}
\begin{proof}
By symmetry there are four products. In characteristic $3$, $u_1^3 = \theta^3$ and $u_2^3 = 1 + 2\theta^3$,
and since $u_2^2 = 1 + \theta + \theta^2$, also $u_1^2u_2 = \theta^2 + 2\theta^3$ and
$u_1u_2^2 = \theta + \theta^2 + \theta^3$. By \eqref{eq:tracevalues} their traces are $-1$, $1 - 2 = -1$,
$-1 - 2 = 0$ and $-1 - 1 - 1 = 0$, in $\F_3$.
\end{proof}

An exhaustive search shows that no compatible set in $\F_{81}$ has size $3$, so a compatible pair is the largest
possible.

\section{Outer codes from the tower}\label{sec:outer}

The outer codes live on the Garcia--Stichtenoth tower \cite{GS96}. Let $\ell$ be a power of a prime $p$ and
$q = \ell^2$. The tower starts from the rational function field $\mathcal F_0 = \F_q(x_0)$ and adjoins one
root at a time, $\mathcal F_{i+1} = \mathcal F_i(x_{i+1})$ with
\begin{equation}\label{eq:gs}
  x_{i+1}^\ell + x_{i+1} = \frac{x_i^\ell}{x_i^{\ell-1} + 1}.
\end{equation}
Set $\xi = x_0^\ell + x_0$ and $z = \xi^{\ell-1}$. In $\mathcal F_i$ let $D_i$ be the sum of the places above $z = 1$,
let $A_i$ be the sum of the places above $\xi = 0$, and let $P_\infty$ be the place above $x_0 = \infty$. For a place
$P$ of $\mathcal F_i$ write $e_P$ for its ramification index over $\F_q(\xi)$. Here, a place $P$ lies above
$\xi = \alpha$ if the function $\xi$ takes the value $\alpha$ at $P$. The ramification index $e_P$ is the multiplicity
of this value at $P$, and $P$ is unramified if $e_P = 1$. A place is totally ramified in an extension if the ramification index
equals the degree of the extension.

For the codes, we need only the number $n_i$ of evaluation places, the genus $g_i$, the divisor $\Delta_i$ of
\eqref{eq:tower2}, and the residue $1$ of $\eta$ at every evaluation place. The statements on ramification are used
to compute $\Delta_i$.

\begin{proposition}[\cite{GS96,MarquesQuoos}]\label{prop:tower}
Let $\ell$ be any prime power, $q = \ell^2$ and $i \ge 0$. Then $\F_q$ is the full constant field of
$\mathcal F_i$;\footnote{That is, $\mathcal F_i$ is the function field of a curve over $\F_q$ that remains
irreducible over every extension of $\F_q$.} $D_i$ consists of $n_i = (\ell-1)\ell^{i+1}$ rational places;
$\mathcal F_i/\F_q(\xi)$ is unramified away from $\xi = 0$ and $\xi = \infty$; above $\xi = \infty$ lies only
$P_\infty$, which is rational; and above each $x_0 = \beta$ with $\beta^\ell + \beta = 0$ and $\beta \ne 0$ lies a single place,
totally ramified over $\mathcal F_0$. The genus of $\mathcal F_i$ is
\begin{equation}\label{eq:tower1}
  g_i = \bigl(\ell^{(i+1)/2} - 1\bigr)^2 \ \text{ for odd } i, \qquad
  g_i = \bigl(\ell^{i/2+1} - 1\bigr)\bigl(\ell^{i/2} - 1\bigr) \ \text{ for even } i,
\end{equation}
and, with the sum over the places $P$ of $A_i$,
\begin{equation}\label{eq:tower2}
  \Delta_i := \sum_{P} (\ell e_P - 2)\,P + (\ell^{i+1} - 2)\,P_\infty = D_i + (\eta), \qquad \eta = \frac{dz}{z-1},
\end{equation}
where $\eta$ has a simple pole with residue $1$ at every place of $D_i$.
\end{proposition}

Apart from \eqref{eq:tower2}, the statements of the proposition are in \cite{GS96}; see also
\cite[Section~3]{MarquesQuoos}. The identity \eqref{eq:tower2} is \cite[Lemma~5.3]{MarquesQuoos}, written with the
ramification indices $e_P$; a short proof is given after Lemma~\ref{lem:originaltower}. Their
$t = (x_0^{\ell^2} - x_0)/(x_0^\ell + x_0)$ equals $z - 1$, and their $T_{i+1}$ is our $\mathcal F_i$. The companion
paper \cite{PaperI} works instead with Stichtenoth's Galois closure of the tower \cite{StichtenothTransitive}, as
San-Jos\'e \cite{SanJose} does for $\ell = 2^r$; the original tower suffices.

In particular $\Delta_i \ge 0$, $\deg\Delta_i = n_i + 2g_i - 2$ and $g_i/n_i \to 1/(\ell-1)$. Since $\eta$ has residue $1$ at
every evaluation place, the residue argument of Section~\ref{sec:ag} applies with unit weights, so for $G$
supported on $A_i$ and $P_\infty$, $\CL(D_i, G)$ is a triorthogonal space whenever $3G \le \Delta_i$. The support of
$\Delta_i$ has small degree. Indeed, $\sum_P e_P\deg P = [\mathcal F_i : \F_q(\xi)] = \ell^{i+1}$ over the places $P$ of
$A_i$, so comparing degrees in \eqref{eq:tower2} gives $\deg A_i = \ell^{i+1} - g_i$, which is $O(\sqrt{n_i})$ by
\eqref{eq:tower1}. When $3 \mid \ell$, every coefficient of $\Delta_i$ is $\ell e_P - 2 \equiv 1 \pmod 3$, so
\begin{equation}\label{eq:roundingloss}
  \deg\lfloor\Delta_i/3\rfloor = \frac{n_i + 2g_i - 2 - \Lambda_i}{3}, \qquad \Lambda_i = \deg(A_i + P_\infty) = \ell^{i+1} - g_i + 1 .
\end{equation}
So rounding lowers the degree by $\Lambda_i/3$; for $\ell = 9$, $\Lambda_i$ is $10$, $18$, $90$ and $162$ at $i = 0, 1, 2, 3$.

\begin{lemma}\label{lem:originaltower}
On $\mathcal F_i$, $(z - 1) = D_i - n_iP_\infty$. Hence $\eta = d(z-1)/(z-1)$ and $\Delta_i = (dz) + n_iP_\infty$.
\end{lemma}
\begin{proof}
Every $\alpha \in \F_q$ has $\alpha^\ell + \alpha = \Tr_{\F_q/\F_\ell}(\alpha) \in \F_\ell$, so $z - 1$ is the product of the
$x_0 - \alpha$ with $\alpha^\ell + \alpha \ne 0$. The places of $D_i$ are unramified over $\mathcal F_0$, so each $x_0 - \alpha$ is a
local parameter at the places of $D_i$ above $x_0 = \alpha$, and $x_0$ has its only pole at $P_\infty$, of order $\ell^i$
because $P_\infty$ is totally ramified over $\mathcal F_0$. So $(z - 1) = D_i - (\ell^2 - \ell)\ell^iP_\infty = D_i - n_iP_\infty$,
and $\Delta_i = D_i + (dz) - (z - 1) = (dz) + n_iP_\infty$.
\end{proof}

\emph{Proof of \eqref{eq:tower2}.} The proof of Lemma~\ref{lem:originaltower} does not use \eqref{eq:tower2}: it
shows that $z - 1$ is a local parameter at the places of $D_i$, so $\eta = d(z-1)/(z-1)$ has residue $1$ there, and
that $D_i + (\eta) = (dz) + n_iP_\infty$. Since $\ell = 0$ in $\F_q$, $dz = (\ell-1)\xi^{\ell-2}\,d\xi = -\xi^{\ell-2}\,d\xi$.
In $\mathcal F_i$, $(\xi) = \sum_P e_PP - \ell^{i+1}P_\infty$, with the sum over the places of $A_i$, and
$(d\xi) = -2\ell^{i+1}P_\infty + \operatorname{Diff}(\mathcal F_i/\F_q(\xi))$ \cite{Stichtenoth}. Hence
\[
  (dz) + n_iP_\infty = \sum_P (\ell - 2)e_P\,P - \ell^{i+1}P_\infty + \operatorname{Diff}(\mathcal F_i/\F_q(\xi)) ,
\]
and \eqref{eq:tower2} says exactly that every place $Q$ ramified in $\mathcal F_i/\F_q(\xi)$ has different exponent
$2(e_Q - 1)$. This holds in each step. In $\mathcal F_0/\F_q(\xi)$, given by $x_0^\ell + x_0 = \xi$, only $P_\infty$
ramifies, and $\xi$ has a simple pole there. In $\mathcal F_{j+1}/\mathcal F_j$, above $P_\infty$ and above each
$x_0 = \beta$ with $\beta^\ell + \beta = 0$ and $\beta \ne 0$, the right-hand side of \eqref{eq:gs} has a simple pole,
by induction on $j$. In both cases the extension is of Artin--Schreier type and the place is totally ramified
with different exponent $2(\ell - 1)$ \cite[Section~3.7]{Stichtenoth}. Above $x_0 = 0$, a place is either
unramified in a step or totally ramified with different exponent $2(\ell - 1)$ \cite[Lemma~3.5]{GS96}; see also
\cite[Lemma~3.1]{MarquesQuoos}. Since $e'\cdot 2(e - 1) + 2(e' - 1) = 2(ee' - 1)$, transitivity of the different
\cite{Stichtenoth} gives the exponent $2(e_Q - 1)$ over $\F_q(\xi)$. \qed

\begin{remark}[The rational level]\label{rem:level0}
At $i = 0$ the curve is the projective line, and the evaluation points, the divisors and the
Riemann--Roch spaces are explicit. We have $D_0 = \{a \in \F_q : a^\ell + a \ne 0\}$, $n_0 = \ell^2 - \ell$,
$g_0 = 0$, $\Delta_0 = (\ell-2)(A_0 + P_\infty)$, and $\mathcal L(c(A_0 + P_\infty)) = \{h(x_0)/\xi^c : \deg h \le c(\ell+1)\}$.
So the codes $\CL(D_0, c(A_0 + P_\infty))$ are generalized Reed--Solomon codes. Over $\F_{81}$, the divisor
$G = 2(A_0 + P_\infty) = \lfloor\Delta_0/3\rfloor$ gives a $[72, 21]_{81}$ code.
\end{remark}

\section{Good qutrit codes}\label{sec:codes}

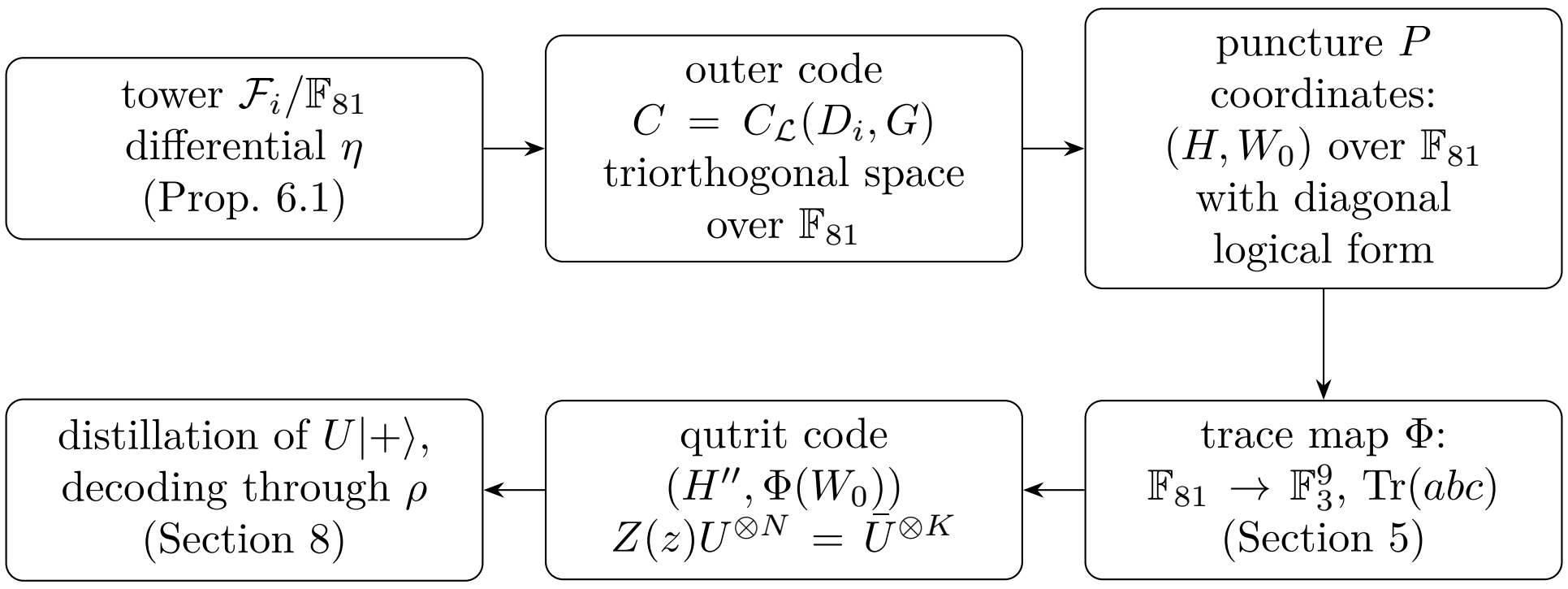
\begin{figure}[t]
\centering
\begin{tikzpicture}[node distance=5mm and 5mm, box/.style={draw, rounded corners, align=center,
  font=\small, inner sep=4pt, text width=3.6cm}, >=Stealth]
\node[box] (a) {tower $\mathcal F_i/\F_{81}$\\ differential $\eta$\\ (Prop.~\ref{prop:tower})};
\node[box, right=of a] (b) {outer code $C = \CL(D_i, G)$\\ triorthogonal space\\ over $\F_{81}$};
\node[box, right=of b] (c) {puncture $P$ coordinates:\\ $(H, W_0)$ over $\F_{81}$\\ with diagonal logical form};
\node[box, below=9mm of c] (d) {trace map $\Phi$:\\ $\F_{81} \to \F_3^9$, $\Tr(abc)$\\ (Section~\ref{sec:trace})};
\node[box, left=of d] (e) {qutrit code\\ $(H'', \Phi(W_0))$\\ $Z(z)U^{\otimes N} = \bar U^{\otimes K}$};
\node[box, left=of e] (f) {distillation of $U|+\rangle$,\\ decoding through $\rho$\\ (Section~\ref{sec:distill})};
\draw[->] (a) -- (b); \draw[->] (b) -- (c); \draw[->] (c) -- (d); \draw[->] (d) -- (e); \draw[->] (e) -- (f);
\end{tikzpicture}
\caption{The construction of Theorem~\ref{thm:qutrit}.}\label{fig:pipeline}
\end{figure}

We now combine the outer codes of Section~\ref{sec:outer}, puncturing (Lemma~\ref{lem:puncture}) and the
trace map of Section~\ref{sec:trace}, as illustrated in Figure~\ref{fig:pipeline}.

In the main theorem, the parameter $\kappa$ is the fraction of outer coordinates that are deleted by puncturing. A
larger $\kappa$ gives a higher rate and smaller guaranteed distances.

\begin{theorem}\label{thm:qutrit}
For every $\kappa$ with $0 < \kappa < 1/6$ there are qutrit CSS codes of lengths
$N_i \to \infty$ satisfying $(G_3)$, with
\[
  \frac{K_i}{N_i} \to \frac{2\kappa}{9(1-\kappa)}, \qquad
  \liminf \frac{d_{Z,i}}{N_i} \ge \frac{1-6\kappa}{54(1-\kappa)}, \qquad
  \liminf \frac{d_{X,i}}{N_i} \ge \frac{7-12\kappa}{27(1-\kappa)},
\]
on which, for suitable $z_i$ and a suitable logical basis, $Z(z_i)U^{\otimes N_i}$ acts as
$\bar U^{\otimes K_i}$. The limits satisfy $\delta_Z \ge 1/54 - 5R/12$, with $0 < R < 2/45$.
\end{theorem}

\begin{proof}
Let $\ell = 9$, $q = 81$, and let $\varphi$ be the map \eqref{eq:phi81}, with $m = 4$, $s = 9$ and $d_{\rm in} = 4$.

\emph{Outer code.} At level $i$ of the tower over $\F_{81}$ (Proposition~\ref{prop:tower}), put
$G = \lfloor\Delta_i/3\rfloor$. Then $3G \le \Delta_i$, so $C = \CL(D_i, G)$ is a triorthogonal space. Here
$n_i = 8\cdot 9^{i+1}$, so $\Lambda_i = n_i/8 - g_i + 1$ in \eqref{eq:roundingloss}, and $\deg G = 7n_i/24 + g_i - 1$.
Since $g_i = 9^{i+1} - \deg A_i < n_i/8$,
\[
  d(C^\perp) \ge \deg G - 2g_i + 2 = \frac{7n_i}{24} - g_i + 1 > \frac{n_i}6, \qquad
  d(C) \ge n_i - \deg G = \frac{17n_i}{24} - g_i + 1 > \frac{7n_i}{12} .
\]

\emph{Puncturing.} Let $P = \lfloor \kappa n_i\rfloor$. Since $\kappa < 1/6$, we have
$P < n_i/6 \le d(C^\perp)$ and $P < d(C)$, so Lemma~\ref{lem:puncture} applies. It gives a code
$(H, W_0)$ over $\F_{81}$ satisfying $(G_3)$, a basis $\pi(h_1), \dots, \pi(h_P)$ of $H$ modulo $W_0$ with
$\tau(\pi(h_j), \pi(h_{j'}), \pi(h_{j''})) = -[j = j' = j'']$, and the bounds $\dZ \ge d(C^\perp) - P$ and
$\dX \ge d(C) - P$.

\emph{Reduction.} Let $u_1, u_2$ be the compatible pair of Lemma~\ref{lem:compatible}, and put
\[
  b_{a,j} = \Phi\bigl(u_a\pi(h_j)\bigr) \quad (a = 1, 2,\ j \le P), \qquad
  H'' = \Phi(W_0) + \operatorname{span}_{\F_3}\{b_{a,j}\} .
\]
The $b_{a,j}$ are linearly independent modulo $\Phi(W_0)$. Indeed, if $\sum\lambda_{a,j}b_{a,j} \in \Phi(W_0)$
with $\lambda_{a,j} \in \F_3$, then, since $\Phi$ is injective, $\sum_j(\lambda_{1,j}u_1 + \lambda_{2,j}u_2)\pi(h_j)
\in W_0$; by Lemma~\ref{lem:puncture} each coefficient $\lambda_{1,j}u_1 + \lambda_{2,j}u_2$ vanishes, and since
$u_1, u_2$ are linearly independent over $\F_3$, all $\lambda_{a,j}$ vanish. By
Proposition~\ref{prop:reduction}, $(H'', \Phi(W_0))$ satisfies $(G_3)$, with
\[
  N'' = 9(n_i - P), \qquad K'' = 2P, \qquad \dZ'' \ge d(C^\perp) - P, \qquad \dX'' \ge 4\bigl(d(C) - P\bigr),
\]
and by Lemma~\ref{lem:compatible} its logical form on the basis $b_{a,j}$ is
\[
  \Tr\bigl(u_au_{a'}u_{a''}\bigr)\,\tau\bigl(\pi(h_j),\pi(h_{j'}),\pi(h_{j''})\bigr)
  = [a = a' = a'']\,[j = j' = j''] .
\]
The sign from puncturing cancels the sign in Lemma~\ref{lem:compatible}, which is why the logical gate will be
$\bar U$ and not $\bar U^{-1}$. The logical form is the diagonal form $\sum_{a,j} x_{a,j}^3$, so $\Ktau = K$. In the terminology of
\cite[Def.~5]{PrakashCyclic}, the code with logical rows $b_{a,j}$ is triorthogonal, with every
$\lambda_{a,j} = 1$.

\emph{Correction.} We now choose $z$ so that $Z(z)U^{\otimes N}$ acts as $\bar U^{\otimes K}$. Start from any
$z$ as in Proposition~\ref{prop:qutritgate}, and write elements of $H''/\Phi(W_0)$ as $x = \sum x_{a,j}b_{a,j}$. Since the logical
form is diagonal, the correction terms in \eqref{eq:Fcocycle} vanish for vectors supported on different
basis vectors, so $F(x) = \sum_{a,j} F(x_{a,j}b_{a,j})$, and each $x_{a,j}b_{a,j}$ is $0$ or $\pm b_{a,j}$.
It therefore suffices to arrange $F(\pm b_{a,j}) = \pm 1$, since then $F(x) = \sum_{a,j}\iota(x_{a,j})$,
which is the exponent of $\bar U^{\otimes K}$.

Fix $b = b_{a,j}$. By Lemma~\ref{lem:cube}, $F(b) \equiv \bar\tau(b,b,b) = 1 \pmod 3$, so
$F(b) = \sigma_{a,j}$ for some $\sigma_{a,j} \in \{1, 4, 7\}$; on this logical qutrit the gate is
$\bar U^{\sigma_{a,j}} = \bar Z^{(\sigma_{a,j}-1)/3}\bar U$, so a logical $Z$-correction suffices. By \eqref{eq:Fcocycle} with $x = b$ and
$y = -b$, whose correction term $\bar\tau(b,b,-b) + \bar\tau(b,-b,-b) = -1 + 1$ vanishes, we get
$F(-b) = F(0) - F(b) = -\sigma_{a,j}$. Now replace $z$ by $z + z'$, where $z' \perp \Phi(W_0)$ and
$3z'\cdot b_{a,j} = 1 - \sigma_{a,j}$ for all $a$ and $j$; such a $z'$ exists because the $b_{a,j}$ are
independent modulo $\Phi(W_0)$. Proposition~\ref{prop:qutritgate} still applies, since $z' \perp \Phi(W_0)$,
and the change adds $\pm(1 - \sigma_{a,j})$ to $F(\pm b_{a,j})$, so that now $F(\pm b_{a,j}) = \pm 1$.

\emph{Parameters.} With $P/n_i \to \kappa$, $d(C^\perp) \ge n_i/6$ and $d(C) \ge 7n_i/12$, the bounds above
give
\begin{gather*}
  \frac{K''}{N''} \to \frac{2\kappa}{9(1-\kappa)}, \qquad
  \frac{\dZ''}{N''} \ge \frac{n_i/6 - P}{9(n_i - P)} \to \frac{1 - 6\kappa}{54(1-\kappa)}, \\
  \frac{\dX''}{N''} \ge \frac{4(7n_i/12 - P)}{9(n_i - P)} \to \frac{7 - 12\kappa}{27(1-\kappa)} .
\end{gather*}
Finally, $\frac{1-6\kappa}{54(1-\kappa)} = \frac1{54} - \frac56\cdot\frac{\kappa}{9(1-\kappa)} = \frac1{54} - \frac{5R}{12}$.
\end{proof}

In these codes, each deleted coordinate carries two logical qutrits, one for each element of the
compatible pair, and the logical gate is diagonal. Taking $u_a$ over a whole $\F_3$-basis of $\F_{81}$
instead gives four logical qutrits per deleted coordinate, with a block-diagonal but non-diagonal
logical form.

Table~\ref{tab:qutrit} lists small examples. Over $\F_9 = \F_3[\theta]/(\theta^2 + 1)$ and
$\F_{27} = \F_3[\theta]/(\theta^3 - \theta - 1)$ they use the inner maps
\begin{gather*}
a_0 + a_1\theta \mapsto (a_0,\ 2a_0 + a_1,\ 2a_0 + 2a_1), \\
a_0 + a_1\theta + a_2\theta^2 \mapsto (a_1,\ a_1 + a_2,\ a_1 + 2a_2,\ a_0,\ a_0 + a_1 + a_2,\ a_0 + 2a_1 + a_2),
\end{gather*}
which satisfy \eqref{eq:traceid}, with compatible sets $\{1\}$ and
$\{\theta^2, \theta^2 - 1\}$.

Appendix~\ref{app:twodivisor} gives a second family, built from the two-divisor outer codes of
\cite{PaperI} without puncturing. The second family has higher rate and satisfies $R + 6\delta_Z \ge 1/9$. The
logical gate is non-Clifford in every direction on all but $o(N)$ logical qutrits, but is not $\bar U^{\otimes K}$.

\begin{table}[t]
\centering\small
\begin{tabular}{@{}lcll@{}}
\toprule
outer code & $P$ & logical form & qutrit code\\
\midrule
RS $[9,3]_9$ & 1 & diagonal & $[[24,1,3]]_3$\\
RS $[9,3]_9$ & 1 & block-diagonal & $[[24,2,3]]_3$\\
RS $[9,3]_9$ & 2 & block-diagonal & $[[21,4,2]]_3$\\
GRS $[8,3]_{27}$ & 1 & diagonal & $[[42,2,3]]_3$\\
RS $[27,4]_{27}$ & 1 & block-diagonal & $[[156,3,4]]_3$\\
tower $\mathcal F_0$, $[72,21]_{81}$ (Remark~\ref{rem:level0}) & 1 & diagonal & $[[639,2,21\text{--}29]]_3$\\
tower $\mathcal F_0$, $[72,21]_{81}$ & 2 & block-diagonal & $[[630,8,20\text{--}29]]_3$\\
\bottomrule
\end{tabular}
\caption{Qutrit codes from trace reduction at genus $0$, with the outer code punctured at $P$ points.
Logical rows $\Phi(u_a\pi(h_j))$ with $\{u_a\}$ a compatible set (Lemma~\ref{lem:compatible}) give a
diagonal logical form and the gate $\bar U^{\otimes K}$; with $\{u_a\}$ an $\F_3$-basis of $\F_q$ the form
is block-diagonal. We verified $(G_3)$ and $\Ktau = K$ for every code, and the logical gate on every
logical basis state for the first four. A range runs from the bound $d(C^\perp) - P$ to the weight of an
explicit logical operator; other distances are exact.}\label{tab:qutrit}
\end{table}

\begin{remark}[The Pauli correction]\label{rem:repeat}
The correction $Z(z)$ is a Pauli operator, so it consumes no magic states. It need not be applied at all, since it can
be tracked classically, in the Pauli frame, and taken into account when the qutrits are measured.

The correction can also be removed from the code itself. Since $U^3 = Z$, we have $Z^yU = U^{1+3y}$, and
$U^7 = U^{-2}$ because $U^9 = 1$; moreover $U^{-1}$ is $U$ with the basis relabeled by $j \mapsto -j$. So
replace coordinate $l$ of the code by one copy if $z_l = 0$, by four copies if $z_l = 1$, and by two copies
with the sign of the coordinate reversed if $z_l = 2$. This turns
$Z(z)U^{\otimes N}$ into $U^{\otimes\tilde N}$ with $\tilde N \le 4N$. A coordinate replaced in this way
contributes to $\tau$ with multiplicity $1$, $4$ or $-2$, all congruent to $1$ modulo $3$, so $\tau$ is
unchanged modulo $3$ and $(G_3)$ still holds. The distances do not decrease, since summing a $Z$-logical
operator over the copies of each coordinate, with their signs, gives a $Z$-logical operator of the original
code. The resulting codes have $\tilde R \ge R/4$ and $\tilde\delta_Z \ge \delta_Z/4$.
\end{remark}

\section{Distillation}\label{sec:distill}

We now turn the codes of Theorem~\ref{thm:qutrit} into a distillation protocol
(Section~\ref{sec:protocol}), give an efficient decoder for it (Section~\ref{sec:decoder}), and show
that it distills $U|+\rangle$ with constant overhead (Section~\ref{sec:overhead}).

\subsection{The protocol}\label{sec:protocol}

As in \cite{BravyiHaah,WHY,SanJose}, we take Clifford operations, Pauli measurements and classical
computation to be noiseless. The input is a product $\varrho_1 \otimes \dots \otimes \varrho_N$ of noisy copies of
the magic state $|A\rangle = U|+\rangle$ of Section~\ref{sec:qutrits}, with infidelity
$1 - \langle A|\varrho_l|A\rangle \le \varepsilon$. Let $(H, W_0)$ be a code with
$Z(z)U^{\otimes N} = \bar U^{\otimes K}$ on the code space, in a fixed logical basis. The protocol is:
\begin{enumerate}
\item prepare the logical state $|\bar +\rangle^{\otimes K}$;
\item twirl each input by $(UXU^\dagger)^r$ for a uniformly random $r \in \F_3$, which turns its noise
into a $Z$-error (Lemma~\ref{lem:errors}); then apply $U$ to each of the $N$ qutrits by state injection,
consuming one input each, and apply $Z(z)$;
\item measure $X(a)$ for $a$ in a basis of $W_0$;
\item apply $Z(-\hat e)$, where $\hat e$ is computed from the outcomes by a $Z$-decoder, either a vector of minimum weight
with the observed outcomes or the output of the efficient decoder of Section~\ref{sec:decoder};
\item apply the inverse of the encoding circuit and output the $K$ logical qutrits.
\end{enumerate}
Without noise the output is $\bar U^{\otimes K}|\bar+\rangle^{\otimes K}$, that is, $|A\rangle^{\otimes K}$. If
step 4 is replaced by postselection on trivial outcomes, as in \cite{BravyiHaah}, the same codes give
$\gamma = \log(N/K)/\log\dZ \to 0$, since $N/K$ is bounded and $\dZ \to \infty$. With decoding,
Corollary~\ref{cor:distill} gives constant overhead.

\begin{lemma}\label{lem:errors}
After step 2 the block is in the state $Z(e)|\psi\rangle$, up to a global phase, where $|\psi\rangle$ is the
encoding of $|A\rangle^{\otimes K}$ and $e \in \F_3^N$ is random with independent coordinates,
$\Pr[e_l \ne 0] \le \varepsilon$. The outcomes in step 3 depend only on $e$, and they determine the inner
products $a \cdot e$, $a \in W_0$.
\end{lemma}
\begin{proof}
\emph{Twirling.} Consider first a single input $\varrho_l$. Since $U$ lies in the third level of the Clifford
hierarchy, $C = UXU^\dagger$ is a Clifford operator, and $C^3 = 1$. Its eigenvectors are
$UZ^j|+\rangle = Z^jU|+\rangle = Z^j|A\rangle$, $j \in \F_3$, with the distinct eigenvalues $\omega^{-j}$.
Averaging $C^r\varrho_lC^{-r}$ over $r \in \F_3$ therefore removes the off-diagonal terms in this basis and
turns $\varrho_l$ into $\sum_j p_{l,j}Z^j|A\rangle\langle A|Z^{-j}$, with $p_{l,0} = \langle A|\varrho_l|A\rangle \ge 1 - \varepsilon$.
So input $l$ is $Z^{e_l}|A\rangle$, where $e_l$ is random with $\Pr[e_l \ne 0] \le \varepsilon$, independently for
different $l$.

\emph{Injection.} Let a data qutrit be in the state $|\phi\rangle = \sum_j\phi_j|j\rangle$, and an ancilla in
the state $Z^e|A\rangle = 3^{-1/2}\sum_k \omega^{ek}\zeta^{\iota(k)}|k\rangle$. Apply the Clifford gate
$|j\rangle|k\rangle \mapsto |j-k\rangle|k\rangle$ to data and ancilla, and measure the data qutrit in the standard
basis. If the outcome is $m$, then $j = k + m$, and the ancilla, which now takes the place of the data
qutrit, is left in the state
\[
  \sum_k \phi_{k+m}\,\omega^{ek}\zeta^{\iota(k)}|k\rangle = Z^eUX^{-m}|\phi\rangle ,
\]
up to normalization. Apply the Clifford correction $C^m = UX^mU^\dagger$, which does not depend on $e$.
Since $Z^e$ commutes with $U$ and $X^mZ^eX^{-m} = \omega^{-me}Z^e$,
\[
  C^m Z^eUX^{-m}|\phi\rangle = UX^mZ^eX^{-m}|\phi\rangle = \omega^{-me}\,Z^eU|\phi\rangle .
\]
So injection with the input $Z^e|A\rangle$ applies $Z^eU$, up to a phase.

\emph{The block.} Injecting into all $N$ qutrits of $|\bar+\rangle^{\otimes K}$ and then applying $Z(z)$
leaves the block, up to a global phase, in the state
\[
  Z(z)Z(e)U^{\otimes N}|\bar+\rangle^{\otimes K} = Z(e)\,Z(z)U^{\otimes N}|\bar+\rangle^{\otimes K} = Z(e)|\psi\rangle ,
\]
since $Z(z)U^{\otimes N} = \bar U^{\otimes K}$ on the code space. Finally, $|\psi\rangle$ is fixed by every
$X(a)$ with $a \in W_0$, and $X(a)Z(e) = \omega^{-a\cdot e}Z(e)X(a)$, so $Z(e)|\psi\rangle$ is an eigenvector of
$X(a)$ with eigenvalue $\omega^{-a\cdot e}$. Measuring $X(a)$ therefore gives $\omega^{-a\cdot e}$ with
certainty, which determines $a\cdot e$.
\end{proof}

\subsection{Efficient decoding}\label{sec:decoder}

Decoding the qutrit code directly would mean decoding a long code over $\F_3$ with no visible structure.
Following San-Jos\'e \cite[Lemma~C.1 and Prop.~C.3]{SanJose}, the adjoint $\rho$ of \eqref{eq:adjoint}
reduces it to decoding the outer code, for which algebraic decoders exist. Write $\rho_L$ for $\rho$ applied
to each of the $L$ blocks of $s$ qutrits, and call a block of $e \in (\F_3^s)^L$ \emph{hit} if $e$ is nonzero
there.

\begin{proposition}[Decoding through the trace adjoint]\label{prop:tracedecoder}
Let $\varphi : \F_q \to \F_3^s$ be as in Corollary~\ref{cor:phi}, $W_0 \subseteq \F_q^L$ an $\F_q$-linear code
with basis $v_1, \dots, v_k$, and $\Phi(W_0) \subseteq H'' \subseteq \Phi(\F_q^L)$, as in
Proposition~\ref{prop:reduction}. Suppose an algorithm returns $u \in \F_q^L$ from its syndrome
$(v_b\cdot u)_b$ whenever $\wt(u) \le r$, that is, a syndrome decoder for $W_0^\perp$ up to weight $r$. Then from the $X$-syndrome of a $Z$-error $e \in (\F_3^s)^L$,
measured on the generators $\Phi(\beta_jv_b)$ with $\beta_1, \dots, \beta_m$ an $\F_3$-basis of $\F_q$, one
computes $\hat e$ such that $Z(e - \hat e)$ is a $Z$-stabilizer of the code $(H'', \Phi(W_0))$ whenever at
most $r$ blocks of $e$ are hit; in particular whenever $\wt(e) \le r$. Apart from the call to the
algorithm this takes $O(mk + sL)$ operations.
\end{proposition}
\begin{proof}
The idea is that the $X$-syndrome of $e$ is the outer syndrome of $u = \rho_L(e) \in \F_q^L$, and that
$u$ is supported on the hit blocks. Indeed, by \eqref{eq:adjoint} the outcome for $\Phi(\beta_jv_b)$ is
\[
  e\cdot\Phi(\beta_jv_b) = \sum_c \Tr\bigl(\rho(e_c)\,\beta_j(v_b)_c\bigr) = \Tr\bigl(\beta_j\,(v_b\cdot u)\bigr) .
\]
For fixed $b$ these $m$ values determine $v_b\cdot u$ by Lemma~\ref{lem:trace}; explicitly
$v_b\cdot u = \sum_j \Tr(\beta_j\,(v_b\cdot u))\,\beta^*_j$, with $\beta^*_1, \dots, \beta^*_m$ the trace-dual
basis. Since $u_c = \rho(e_c) = 0$ whenever block $c$ is not hit, $\wt(u) \le r$, and the algorithm returns
$u$.

It remains to lift $u$ back to the qutrits. By Lemma~\ref{lem:trace}(i), the kernel of $\rho$ is
$\{y : y\cdot\varphi(a) = 0 \text{ for all } a\} = \varphi(\F_q)^\perp$, of dimension $s - m$, so $\rho$ is onto. Fix
a linear map $\rho^+ : \F_q \to \F_3^s$ with $\rho\rho^+ = \mathrm{id}$, and put $\hat e = (\rho^+(u_c))_c$. Then
$\rho_L(e - \hat e) = 0$, so $e - \hat e \in (\varphi(\F_q)^\perp)^L$, which is orthogonal to
$\Phi(\F_q^L) \supseteq H''$. Hence $Z(e - \hat e)$ fixes every code state $|c + \Phi(W_0)\rangle$, $c \in H''$.
\end{proof}

We write $C_\Omega(D, G)$ for the dual code $\CL(D, G)^\perp$. The lower bound $\deg G - 2g + 2$ on the distance of
$C_\Omega(D, G)$ from Section~\ref{sec:ag} is called the \emph{designed distance}.

\begin{proposition}[Efficient decoding on the tower]\label{prop:agdecoder}
For the codes of Theorem~\ref{thm:qutrit} at level $i$, let $D_{\rm del}$ be the sum of the
$P = P_i$ places of $D_i$ that are deleted, $D' = D_i - D_{\rm del}$, $L = n_i - P$ and $g = g_i$. Then
$W_0 = \CL(D', G - D_{\rm del})$ and $W_0^\perp = C_\Omega(D', G - D_{\rm del})$, whose designed distance
$d_* = \deg G - P - 2g + 2$ satisfies $d_* \ge n_i/6 - P$ and $d_* - 1 - g \ge n_i/24 - P$. Given bases
of the Riemann--Roch spaces involved, computed once per code,
\begin{enumerate}
\item[\textup{(i)}] the basic algorithm \cite{SkorobogatovVladut} gives a $Z$-decoder that corrects every
error hitting at most $\lfloor(d_* - 1 - g)/2\rfloor$ blocks, in $O(N^3)$ operations; this radius is linear
in $N$ if $\kappa < 1/24$;
\item[\textup{(ii)}] a decoder of $C_\Omega(D', G - D_{\rm del})$ up to half its designed distance, such as
Farr\'an's \cite{Farran}, gives a $Z$-decoder that corrects every error hitting at most
$\lfloor(d_* - 1)/2\rfloor$ blocks, in polynomial time; this is the radius guaranteed for minimum-weight
decoding by the bound $\dZ \ge d_*$.
\end{enumerate}
\end{proposition}
\begin{proof}
An element of $C$ that vanishes on the deleted coordinates is the evaluation of an $f \in \mathcal L(G)$
with zeros at the places of $D_{\rm del}$, which are not in the support of $G$; so
$W_0 = \CL(D', G - D_{\rm del})$, and its dual is $C_\Omega(D', G - D_{\rm del})$
\cite[Thm.~2.2.8]{Stichtenoth}, of designed distance $\deg(G - D_{\rm del}) - (2g - 2)$. From the proof of Theorem~\ref{thm:qutrit},
$\deg G = 7n_i/24 + g - 1$ with $g < n_i/8$, so $d_* = 7n_i/24 - g + 1 - P \ge n_i/6 - P$ and $d_* - 1 - g = 7n_i/24 - 2g - P \ge n_i/24 - P$. The basic
algorithm \cite{SkorobogatovVladut} returns the error vector of a differential AG code from its syndrome
whenever at most $\lfloor(d_* - 1 - g)/2\rfloor$ positions are in error, in polynomial time, and a decoder
up to half the designed distance does so up to $\lfloor(d_* - 1)/2\rfloor$.
Proposition~\ref{prop:tracedecoder} transfers either to the qutrit code.
Farr\'an's algorithm \cite[Thm.~3]{Farran} applies when $2g - 2 < \deg(G - D_{\rm del}) < n_i - P$ and there is a
rational place outside $D'$. The first inequality is $d_* > 0$ and the second is $\deg G < n_i$, and any
place of $D_{\rm del}$ serves as the extra place, as in \cite[Prop.~C.3]{SanJose}. Ehrhard's algorithm
\cite{Ehrhard} also decodes up to half the designed distance, but it needs a designed distance of at least
$4g$ \cite[Thm.~7.6 and Rem.~7.7]{HoholdtPellikaan}, while here $d_* \le 7n_i/24 - g + 1 < 4g$ for $i \ge 1$.
The majority voting of Feng and Rao \cite{FengRao}, extended to arbitrary divisors by Duursma's majority coset
decoding \cite{Duursma}, is another decoder up to half the designed distance; for one-point codes, Sakata,
Justesen, Madelung, Jensen and H{\o}holdt give a fast version \cite{SJMJH}.
\end{proof}

The precomputation consists of bases of Riemann--Roch spaces on $\mathcal F_i$, which general algorithms compute
\cite{Hess}. At genus $0$ the
Riemann--Roch spaces are spaces of polynomials, so no precomputation is needed.

\subsection{Constant overhead}\label{sec:overhead}

\begin{corollary}[Qutrit magic states]\label{cor:distill}
Let $0 < \kappa < 1/6$, $\delta_\kappa = (1-6\kappa)/(54(1-\kappa))$, and let $(H_i, W_{0,i})$ be the codes of
Theorem~\ref{thm:qutrit}, with parameters $N_i, K_i, d_{Z,i}$.
Suppose the $Z$-decoder of step 4 corrects every error of
weight at most $r_i$, up to a $Z$-stabilizer, with $r_i + 1 \ge aN_i$ for some $a > 0$, and let
$\varepsilon < a/\mathrm e$. Then the protocol always returns $K_i$ qutrits from $N_i$ inputs, and
their joint state $\varrho_{\rm out}$ satisfies
\[
  \tfrac12\bigl\|\varrho_{\rm out} - (|A\rangle\langle A|)^{\otimes K_i}\bigr\|_1 \le
  \Bigl(\frac{\mathrm e\varepsilon}{a}\Bigr)^{aN_i},
\]
while the number of inputs per output is $N_i/K_i \to 9(1-\kappa)/(2\kappa)$. This holds with
$a = \delta_\kappa/2$, for every $i$, for minimum-weight decoding. For $\kappa < 1/24$ it also holds, for every $i$
and with $a = (1/24 - \kappa)/(18(1-\kappa))$, for the basic decoder of
Proposition~\ref{prop:agdecoder}(i), which takes polynomial time given bases of the Riemann--Roch spaces,
computed once per code. Hence the qutrit magic state $|A\rangle$ can be distilled with constant overhead
from any input infidelity below $\delta_\kappa/(2\mathrm e)$, and, for $\kappa < 1/24$, with polynomial
classical cost per run from any input infidelity below $a/\mathrm e$.
\end{corollary}
\begin{proof}
We use Lemma~\ref{lem:errors}. For a fixed set of $\nu$ coordinates, the probability that $e$ is nonzero on
all of them is at most $\varepsilon^\nu$, so $\Pr[\wt(e) \ge \nu] \le \binom N\nu\varepsilon^\nu$.

If $\wt(e) \le r$, then $Z(e - \hat e)$ is trivial on the code space, so the corrected block is exactly
$|\psi\rangle$ and the output is $|A\rangle^{\otimes K}$. Since the output for each $e$ is a pure state,
$\varrho_{\rm out} = (1-\mathfrak q)(|A\rangle\langle A|)^{\otimes K} + \mathfrak q\,\sigma$ for a state $\sigma$ and
$\mathfrak q = \Pr[\wt(e) > r]$, and the trace distance is at most $\mathfrak q$. With $\nu = r + 1 \ge aN$,
\[
  \mathfrak q \le \binom{N}{\nu}\varepsilon^\nu \le \Bigl(\frac{\mathrm eN\varepsilon}{\nu}\Bigr)^\nu
  \le \Bigl(\frac{\mathrm e\varepsilon}{a}\Bigr)^{\nu} \le \Bigl(\frac{\mathrm e\varepsilon}{a}\Bigr)^{aN},
\]
using $\mathrm e\varepsilon/a < 1$. The protocol never discards a run, so it consumes exactly $N_i$ inputs for
$K_i$ outputs, and $N_i/K_i \to 9(1-\kappa)/(2\kappa)$ by Theorem~\ref{thm:qutrit}. For a target error
$\varepsilon_{\rm out}$ one uses the first code of the family with $(\mathrm e\varepsilon/a)^{aN_i} \le \varepsilon_{\rm out}$,
at a cost per output that does not depend on $\varepsilon_{\rm out}$.

It remains to check $a = \delta_\kappa/2$. Let $d_* \ge n_i/6 - P_i$ be the designed distance of
Proposition~\ref{prop:agdecoder}, which is also the lower bound on $\dZ$ from the proof of
Theorem~\ref{thm:qutrit}.
A minimum-weight decoder corrects every error of weight at most $\lfloor(\dZ - 1)/2\rfloor$, because if
$\wt(e) \le \lfloor(\dZ-1)/2\rfloor$, then $e - \hat e \in W_0^\perp$ has weight less than $\dZ$ and hence lies in
$H^\perp$. This radius satisfies $r + 1 \ge d_*/2$, and with $P_i \le \kappa n_i$,
\[
  \frac{r + 1}{N_i} \ge \frac{n_i/6 - P_i}{18(n_i - P_i)} \ge \frac{1/6 - \kappa}{18(1-\kappa)} = \frac{\delta_\kappa}2,
\]
because $(1/6 - x)/(1 - x)$ decreases in $x$. The radius of Proposition~\ref{prop:agdecoder}(i) satisfies
$r + 1 \ge (d_* - 1 - g)/2 \ge (n_i/24 - P_i)/2$, and the same computation gives
$(r + 1)/N_i \ge (1/24 - \kappa)/(18(1-\kappa))$.
\end{proof}

The corollary follows the argument of \cite[Cor.~7.7]{SanJose} for binary codes, after \cite{WHY}. For
example, $\kappa = 1/12$ gives $\delta_\kappa = 1/99$, about $49.5$ noisy copies per output asymptotically,
and a guaranteed threshold $1/(198\,\mathrm e) \approx 1.9\cdot 10^{-3}$ on the input infidelity. These numbers assume minimum-weight decoding and rest on the lower bound for $\dZ$ and a union
bound, so they are likely far from the true values. The overhead counts
noisy copies of $|A\rangle$ only. A decoder up to half the designed distance
(Proposition~\ref{prop:agdecoder}(ii)) would give polynomial classical cost for every $\kappa < 1/6$, with
$a = \delta_\kappa/2$.

\section{Explicit codes on the original tower}\label{sec:explicit}

The tower \eqref{eq:gs} is given by explicit equations. This section gives a family of codes on it that
can be constructed in polynomial time, and computes codes at the first two levels of positive genus.

Why is a second family needed? The outer codes of Theorem~\ref{thm:qutrit} use Riemann--Roch spaces with poles at
several places, and we have not analyzed the cost of computing bases of these spaces on the tower. One-point codes,
with poles only at $P_\infty$, are easier to compute. However, the differential $\eta$ of Section~\ref{sec:outer} does
not give good one-point codes, because the coefficient of $P_\infty$ in $\Delta$ is too small. For $\ell = 9$, the
condition $3rP_\infty \le \Delta$ gives $r < n/24$, while at high levels a positive bound on the dual distance needs
$r$ of about $n/4$. We therefore use other differentials. The residues of these differentials are weights that need not be equal
to $1$, and in characteristic $3$ the weights can be absorbed by cube roots.

We use the notation of
Section~\ref{sec:outer}, with $k$ in place of $i$, and write $D$, $n$, $g$ and $\Delta$ for $D_k$, $n_k$, $g_k$ and $\Delta_k$.

\subsection{Weighted one-point codes}

Let us first record a standard observation, which absorbs weights by cube roots.

\begin{lemma}\label{lem:weightsdual}
Let $C = \CL(D, G)$ over $\F_{3^m}$ and $a \perp \CL(D, 3G)$. Let $S$ be the support of $a$ and $v_i = a_i^{1/3}$ for
$i \in S$. Then $C' = \{(v_ic_i)_{i \in S} : c \in C\}$ is a triorthogonal space,
$d(C'^\perp) \ge d(C^\perp)$, and $d(C') \ge d(C) - (n - |S|)$.
\end{lemma}
\begin{proof}
For $c, c', c'' \in C$ the product $c * c' * c''$ lies in $\CL(D, 3G)$, so
$\sum_{i \in S}(v_ic_i)(v_ic'_i)(v_ic''_i) = \sum_i a_ic_ic'_ic''_i = 0$; cube roots exist and are unique because
$x \mapsto x^3$ is a field automorphism. Scaling preserves weights. A vector supported on $S$ is orthogonal to
the restriction of $C$ to $S$ if and only if its extension by zeros is orthogonal to $C$, so the dual of
the restricted code is a shortened code of $C^\perp$. Restricting a word of $C$ to $S$ removes at
most $n - |S|$ nonzero coordinates, which gives the last claim.
\end{proof}

Consider the one-point codes $\CL(D, rP_\infty)$, whose Riemann--Roch spaces are the easiest to compute. For these, suitable vectors
$a$ come from holomorphic differentials, that is, differentials without poles. For a divisor $G$, let $\Omega(G)$ be
the space of differentials $\omega$ with $(\omega) \ge G$, together with $0$. The \emph{Weierstrass semigroup} at
$P_\infty$ is the set of pole orders at $P_\infty$ of the functions with no other poles. The positive integers missing
from the semigroup are the \emph{gaps}, and the \emph{conductor} is the smallest integer from which on no gaps occur.

\begin{lemma}\label{lem:onepointdual}
Let $n \le 3r$. The vectors $(h(P))_{P \in D}$, where $h\,dz$ runs over the holomorphic differentials with
$\operatorname{ord}_{P_\infty}(h\,dz) \ge 3r - n$, form exactly $\CL(D, 3rP_\infty)^\perp$. Hence this dual is nonzero if and only if
$3r \le n + \mathfrak c - 2$, where $\mathfrak c$ is the conductor of the Weierstrass semigroup at $P_\infty$, and each of its
vectors has at most $n + 2g - 2 - 3r$ zero coordinates.
\end{lemma}
\begin{proof}
The dual is $C_\Omega(D, 3rP_\infty)$ \cite[Thm.~2.2.8]{Stichtenoth}, and every differential can be written as $h\eta$. By
Lemma~\ref{lem:originaltower}, $h\eta \in \Omega(3rP_\infty - D)$ if and only if $(h\,dz) \ge (3r-n)P_\infty$. The differential
$dz$ has no zero or pole on $D$, so $\operatorname{res}_P(h\eta) = h(P)$, and $h(P) = 0$ exactly when $h\,dz$ vanishes at $P$.
A holomorphic differential has $2g - 2$ zeros, and its possible orders at $P_\infty$ are $\gamma - 1$ for the gaps
$\gamma$, the largest gap being $\mathfrak c - 1$.
\end{proof}

By \cite{PST98}, $\mathfrak c = \ell^{k+1} - \ell^{\lfloor (k+2)/2\rfloor}$, so $\mathfrak c/g \to 1$.

\begin{proposition}\label{prop:explicit}
Let $\ell = 9$ and let $\varphi$ be the map \eqref{eq:phi81}. For every $\kappa$ with $0 < \kappa < 1/8$ there are qutrit
CSS codes of lengths $N_k \to \infty$ satisfying $(G_3)$, with
\[
  \frac{K_k}{N_k} \to \frac{2\kappa}{9(1-\kappa)}, \qquad
  \liminf\frac{d_{Z,k}}{N_k} \ge \frac{1 - 8\kappa}{72(1-\kappa)}, \qquad
  \liminf\frac{d_{X,k}}{N_k} \ge \frac{2 - 4\kappa}{9(1-\kappa)},
\]
on which $U^{\otimes N_k}$, followed by a Pauli $Z$ correction, acts as $\bar U^{\otimes K_k}$. The limits satisfy
$\delta_Z \ge 1/72 - 7R/16$, with $0 < R < 2/63$. The outer codes are weighted one-point codes $\CL(D, rP_\infty)$
on $\mathcal F_k$, and the generator matrices, the correction and the logical basis can be computed in time
polynomial in $N_k$.
\end{proposition}

\begin{proof}
Take $r = \lfloor (n + \mathfrak c - 2)/3\rfloor$ and $a \ne 0$ in $\CL(D, 3rP_\infty)^\perp$ (Lemma~\ref{lem:onepointdual}). Apply
Lemma~\ref{lem:weightsdual} to $C = \CL(D, rP_\infty)$. The resulting code $C'$ has length $n' \le n$ and is a
triorthogonal space, with $d(C'^\perp) \ge r - 2g + 2 \ge (n - 5g + 3)/3$, since $\mathfrak c \ge g + 1$, and
$d(C') \ge n - r - (n + 2g - 2 - 3r) \ge (2n - 4g)/3$. Now follow the proof of Theorem~\ref{thm:qutrit} with $C'$
in place of $C$ and $P = \lfloor\kappa n'\rfloor$. This gives $N = 9(n' - P)$, $K = 2P$, $\dZ \ge d(C'^\perp) - P$ and
$\dX \ge 4(d(C') - P)$, and the limits follow from $n' \le n$ and $g/n \to 1/8$. Eliminating
$\kappa = 9R/(2 + 9R)$ gives $(1/8 - \kappa)/(1 - \kappa) = 1/8 - 63R/16$.

For the complexity, apart from bases of $\mathcal L(rP_\infty)$ and $\mathcal L(3rP_\infty)$, the construction consists of
linear algebra over $\F_{81}$ or $\F_3$ in dimension $O(N)$ and $n$ cube roots. Shum et al.\ \cite{ShumEtAl} give a polynomial-time
algorithm for one-point codes on this tower, and Aleschnikov gives an explicit integral basis of the integral
closure of $\F_q[x_0, x_0^{-1}]$ in $\mathcal F_k$ \cite[Thm.~4.8]{Aleschnikov}, which reduces $\mathcal L(jP_\infty)$, for every
$j \ge 0$, to linear conditions on polynomially many coefficients \cite[Thm.~4.14 and Rem.~4.13]{Aleschnikov}.
\end{proof}

The codes of Theorem~\ref{thm:qutrit} have better constants. Their Riemann--Roch spaces are multipoint, and
general algorithms compute them \cite{Hess}, as in \cite[Remark~C.5]{SanJose}, but we have not analyzed their
cost on this tower. For the codes of Proposition~\ref{prop:explicit}, $W_0 = v * \CL(D', rP_\infty - D_{\rm del})$, where now $D_{\rm del}$ is the sum of the
deleted places and $D'$ the sum of the other places of $S$. Every $v_i$ is nonzero, so any decoder for
$C_\Omega(D', rP_\infty - D_{\rm del})$ applies after rescaling. Since
$d_* - 1 - g \le n/8 - g + o(n) = o(n)$, the basic algorithm of Proposition~\ref{prop:agdecoder}(i) has radius $o(n)$
here, and a decoder up to half the designed distance is needed, as in Proposition~\ref{prop:agdecoder}(ii).

Such a decoder may be available with one-point Riemann--Roch spaces only. A differential in
$\Omega(rP_\infty - D_S)$, with $D_S = D' + D_{\rm del}$ the sum of the places of $S$, may have poles at the places of
$D_{\rm del}$, and only its residues on $D'$ are kept; so $C_\Omega(D', rP_\infty - D_{\rm del})$ is the one-point code
$C_\Omega(D_S, rP_\infty)$ punctured at the deleted places, and its designed distance $d_* = r - P - 2g + 2$ is that
of $C_\Omega(D_S, rP_\infty)$ minus $P$. An errors-and-erasures version of the one-point decoders of
\cite{FengRao,SJMJH}, correcting $t$ errors and the $P$ deleted positions as erasures whenever $2t + P < r - 2g + 2$,
would therefore decode these codes up to half their designed distance. We have not established such a decoder,
and leave it as an open question.

\subsection{The first two levels}

We computed both families at the levels $k = 1$ and $k = 2$; Table~\ref{tab:explicit} lists examples. The
codes at $k = 1$ are given by closed formulas, which we state for the codes of Theorem~\ref{thm:qutrit}. The codes at $k = 2$ were computed with Magma. The code and data are available from the author on request.

\begin{example}[The first level of positive genus]\label{ex:level1}
At $k = 1$, $n = 648$ and $g = 64$. The evaluation points are the $(x_0, x_1) \in \F_{81}^2$ with
$x_0^9 + x_0 \ne 0$ and $x_1^9 + x_1 = x_0^9/h_0$, where $h_0 = x_0^8 + 1$. Put $\Omega^* = \{\gamma \ne 0 : \gamma^9 + \gamma = 0\}$.
Above each $x_0 = \beta \in \Omega^*$ lies a single place $P_\beta$. Since $\deg A_1 = 81 - 64 = 17$, the places over
$x_0 = 0$ are $9$ unramified rational places, $Q_0$ with $x_1 = 0$ and $Q_\gamma$ with $x_1 = \gamma \in \Omega^*$.
So $\Delta = 79(P_\infty + \sum_\beta P_\beta) + 7(Q_0 + \sum_\gamma Q_\gamma)$, and $\mathcal L(\lfloor\Delta/3\rfloor)$ is spanned by the
$x_0^ax_1^j/\xi^2$ with $0 \le a \le 20$ and $0 \le j \le 8$; for $j = 0$ these are the functions of
Remark~\ref{rem:level0}. The triorthogonality of $\CL(D, \lfloor\Delta/3\rfloor)$ thus amounts to the $1525$ identities
$\sum_{P \in D}(x_0^Ax_1^J/\xi^6)(P) = 0$ for $0 \le A \le 60$ and $0 \le J \le 24$. For Proposition~\ref{prop:explicit},
the Weierstrass semigroup at $P_\infty$ is $\langle 9, 72, \dots, 80\rangle$, so $\mathfrak c = 72$ and $r = 239$, and the weights
can be taken to be $a = 1/(x_0^7h_0^8)$, which have no zeros on $D$.
\end{example}

\begin{example}[The second level]\label{ex:level2}
At $k = 2$, $n = 5832$ and $g = 640$, so $\deg A_2 = 89$. The $8$ places over $x_0 = \beta \in \Omega^*$ are totally
ramified, so they account for $8 \cdot 81 = 648$ of $\sum_P e_P\deg P = 729$; the places over $x_0 = 0$ therefore have
total degree $81$ and are unramified. So $\Delta = 727(P_\infty + \sum_\beta P_\beta) + 7\,\mathrm{Con}(x_0 = 0)$, where $\mathrm{Con}$
denotes the conorm, and $\deg\lfloor \Delta/3\rfloor = 2340$ by \eqref{eq:roundingloss}. Riemann--Roch spaces on
$\mathcal F_2 = \mathcal F_1(x_2)$ reduce to computations on $\mathcal F_1$. Since $T^9 + T - f$, where $f = x_1^9/(x_1^8 + 1)$ is the right-hand
side of \eqref{eq:gs}, has unit discriminant away from the poles of $f$, a function $\sum_j c_jx_2^j$ lies in $\mathcal L(G)$
when each $c_j$ lies in an explicit Riemann--Roch space of $\mathcal F_1$, subject to $288$ linear conditions at the
places over $x_0 = 0$ with $x_1 \ne 0$. All dimensions agree with Riemann--Roch for $g = 640$.
\end{example}

\begin{table}[t]
\centering\footnotesize\setlength{\tabcolsep}{4pt}
\begin{tabular}{@{}cllcccc@{}}
\toprule
$k$ & outer code & $d(C^\perp) \ge$ & $P$ & qutrit code & $\dX \ge$ & radius\\
\midrule
$1$ & $\lfloor\Delta/3\rfloor$, $[648, 189]_{81}$ & $126$ & $1$ & $[[5823, 2, 125\text{--}250]]_3$ & $1580$ & $30$\\
    &                                  &       & $10$ & $[[5742, 20, 116\text{--}239]]_3$ & $1544$ & $25$\\
    &                                  &       & $63$ & $[[5265, 126, 63\text{--}164]]_3$ & $1332$ & --\\
    & one-point, $[648, 176]_{81}$       & $113$ & $10$ & $[[5742, 20, 103\text{--}251]]_3$ & $1596$ & $19$\\
\addlinespace
$2$ & $\lfloor\Delta/3\rfloor$, $[5832, 1701]_{81}$ & $1062$ & $1$ & $[[52479, 2, 1061\text{--}2952]]_3$ & $13964$ & $210$\\
    &                                  &        & $10$ & $[[52398, 20, 1052\text{--}2943]]_3$ & $13928$ & $205$\\
    & one-point, $[5832, 1520]_{81}$     & $881$  & $10$ & $[[52398, 20, 871\text{--}2603]]_3$ & $14652$ & $115$\\
\bottomrule
\end{tabular}
\caption{Explicit codes over $\F_{81}$ from Theorem~\ref{thm:qutrit} ($G = \lfloor\Delta/3\rfloor$) and
Proposition~\ref{prop:explicit} (one-point), punctured at $P$ points. The range for $\dZ$ runs from
the bound in the third column minus $P$ to the lightest logical operator found by a random search over unions of fibers. The
radius, in blocks, is that of the basic algorithm (Proposition~\ref{prop:agdecoder}(i)); a dash means none.}\label{tab:explicit}
\end{table}

For every code in Table~\ref{tab:explicit} we verified $(G_3)$, the diagonal logical form and $\Ktau = K$ by computer,
and checked the action of $U^{\otimes N}$ with its correction on random logical states.

\begin{remark}[Overhead exponent]\label{rem:gamma}
Puncturing the outer code $\CL(D, \lfloor\Delta/3\rfloor)$ at $k = 1$, a $[648, 189]_{81}$ code with
$d(C^\perp) \ge 126$, at $P < 126$ points gives, as in the proof of Theorem~\ref{thm:qutrit}, codes
$[[9(648 - P), 2P, \ge 126 - P]]_3$ on which $U^{\otimes N}$, after a Pauli correction, acts as $\bar U^{\otimes 2P}$.
For $P = 63$ this is the code $[[5265, 126, \ge 63]]_3$ of Table~\ref{tab:explicit}, whose overhead exponent
(Section~\ref{sec:msd}) is $\gamma \le \log(5265/126)/\log 63 \approx 0.90$. Over $P$ this bound is smallest at
$P = 70$, where it is about $0.898$. So these explicit codes have $\gamma < 1$ at about $5000$ qutrits, with a
proved lower bound on $\dZ$; the true $\gamma$ can only be smaller. For comparison, the smallest qutrit
punctured Reed--Muller codes with $\gamma < 1$ from the construction of \cite{SahaPrakash} have about $2^{51}$
qutrits \cite[Table~2]{SahaPrakash}. At $k = 2$, the outer code $[5832, 1701]_{81}$ with $d(C^\perp) \ge 1062$
gives in the same way codes $[[9(5832 - P), 2P, \ge 1062 - P]]_3$, and $\gamma \le 0.6$ at about $47000$ qutrits,
for instance for $[[47088, 1200, \ge 462]]_3$ at $P = 600$. This follows from the proof of
Theorem~\ref{thm:qutrit} and the outer code alone; we built the qutrit codes at $k = 2$ only for $P \le 10$.
\end{remark}

\section{Qutrits versus qubits}\label{sec:compare}

Our construction follows San-Jos\'e's binary one \cite{SanJose} step by step, so the two can be compared
directly. The algebraic geometry layer is the same in both characteristics, since the differential
$dz/(z-1)$ gives unit weights on the original tower in every characteristic. The remaining steps are
simpler for qutrits, for the following reasons.
\begin{itemize}
\item \emph{One gate condition.} The phase of $T^{\otimes n}$ depends on pair and triple overlaps
\eqref{eq:weightid}, that of $U^{\otimes N}$ only on triple overlaps (Lemma~\ref{lem:cube}). So the gate
condition for qutrits is the single condition $(G_3)$ (Proposition~\ref{prop:qutritgate}).
\item \emph{A Pauli correction.} A binary triorthogonal code needs a diagonal Clifford correction built
from $S$ and $CZ$ gates \cite{BravyiHaah,SanJose}. A qutrit code needs only a Pauli $Z(z)$, which can be
tracked classically. Repeating coordinates removes it at a cost of at most a factor $4$ in length
(Remark~\ref{rem:repeat}); San-Jos\'e's correction-free codes need instead a second inner map, with an
identity of degree $8$ \cite[Section~6 and Prop.~7.5]{SanJose}.
\item \emph{A cubic trace identity.} Our inner map satisfies
$\sum_p\varphi_p(a)\varphi_p(b)\varphi_p(c) = \Tr(abc)$, of degree $3$ (Corollary~\ref{cor:phi}). The binary
construction needs $\Tr(abc(a + b + c))$, of degree $4$, and in addition the pair identity
$\varphi(a)\cdot\varphi(b) = \Tr(ab)$ (Section~\ref{sec:trace}). Our map has length $9$ for
$\F_{81}$, against $25$ for $\F_{256}$ in \cite{SanJose}.
\item \emph{Better outer codes.} For an identity of degree $\mu$, the residue
argument of Section~\ref{sec:ag} needs $\mu\deg G \le n + 2g - 2$. Since $g \approx n/(\ell - 1)$ on the
tower over $\F_{\ell^2}$, this gives outer codes with relative dual distance up to about
$(\ell - 2\mu + 1)/(\mu(\ell - 1))$, which is $1/6$ for $\mu = 3$ at $\ell = 9$, against $1/28$ at $\ell = 8$ and
$3/20$ at $\ell = 16$ for $\mu = 4$ \cite[Prop.~3.2]{SanJose}. So a binary family of comparable quality needs
$\F_{256}$, a larger field than $\F_{81}$. Weights can be absorbed in both
characteristics, by cube roots or by fourth roots, and there too the degree $\mu$ limits the outer codes. Weighted one-point codes
reach relative dual distance about $(\ell - 2\mu)/(\mu(\ell - 1))$, which is $1/8$ over $\F_{81}$ but $0$ over $\F_{64}$.
\end{itemize}

Table~\ref{tab:compare} compares our guaranteed
parameters with those of the better of San-Jos\'e's two binary families, over $\F_{256}$; like ours, it
implements the target gate exactly after a correction. The qutrit trade-off
$\delta_Z \ge 1/54 - 5R/12$ lies above the binary trade-off $\delta_Z \ge 3/500 - 17R/100$ on its whole
range. At small rate the guaranteed relative $Z$-distance is about three times larger, and the range of rates is
wider. Without correction, the qutrit guarantees are larger by about two orders of magnitude in
distance and three in rate.\footnote{These comparisons are within one construction. Wu, Lin and Cheng
\cite{WuLinCheng} recently reported qubit codes of a different kind, with fully addressable transversal
$T$ gates and a cyclic encoding outside the binary CSS framework, whose rate and relative distance are
both at least $52/2025 \approx 0.026$; such guarantees would exceed ours.}

\begin{table}[t]
\centering\footnotesize\setlength{\tabcolsep}{4pt}
\begin{tabular}{@{}lccc@{}}
\toprule
 & field & largest $R$ & $\delta_Z$ as $R \to 0$\\
\midrule
qutrits, Thm.~\ref{thm:qutrit} & $\F_{81}$ & $2/45 \approx 0.044$ & $1/54 \approx 0.019$\\
qubits, \cite[Cor.~7.4]{SanJose} & $\F_{256}$ & $3/85 \approx 0.035$ & $3/500 = 0.006$\\
\midrule
qutrits, no correction, Rem.~\ref{rem:repeat} & $\F_{81}$ & $1/90 \approx 0.011$ & $1/216 \approx 4.6\cdot 10^{-3}$\\
qubits, no correction, \cite[Cor.~7.6]{SanJose} & $\F_{256}$ & $4.3\cdot 10^{-6}$ & $1/78120 \approx 1.3\cdot 10^{-5}$\\
\bottomrule
\end{tabular}
\caption{Guaranteed parameters of codes on which a transversal gate, with a correction (top) or
without (bottom), acts as $\bar U^{\otimes K}$ (qutrits) or $\bar T^{\otimes K}$ (qubits). The binary
figures are from \cite{SanJose}, after eliminating $\kappa$. All are lower bounds; the transversal
Singleton bound \eqref{eq:bound} is $2R + 3\delta_Z \le 1$ for each of these families.}\label{tab:compare}
\end{table}

\section{Conclusion}\label{sec:conclusion}

We have constructed asymptotically good qutrit codes on which the qutrit analogue of $T$, the gate
$U = \operatorname{diag}(1, \zeta, \zeta^{-1})$, is transversal. On the codes of
Theorem~\ref{thm:qutrit}, $U^{\otimes N}$ followed by a Pauli correction acts exactly as
$\bar U^{\otimes K}$, with $\delta_Z \ge 1/54 - 5R/12$, and repeating coordinates removes the correction. These
codes distill the qutrit magic state $U|+\rangle$ with constant overhead. At low rate, decoding is efficient with the
decoder of Section~\ref{sec:decoder}, given bases of Riemann--Roch spaces. A variant with weighted one-point outer
codes on the explicit Garcia--Stichtenoth tower can be constructed in polynomial time
(Proposition~\ref{prop:explicit}), and we computed codes of both kinds at the
first two levels of positive genus, up to length $52479$ (Table~\ref{tab:explicit}). Already at about $5000$
qutrits, the codes of Theorem~\ref{thm:qutrit} at $k = 1$ have overhead exponent $\gamma < 1$ (Remark~\ref{rem:gamma}).

Two simple facts about $\F_3$ make the construction possible. First, the phase of $U^{\otimes N}$
depends only on triple overlaps, so a single condition modulo $3$ ensures that $U$ acts as a
logical gate. Second, every symmetric trilinear form over $\F_3$ is a sum of cubes, which gives the
cubic trace map that carries codes over $\F_{81}$ to qutrits.

To our knowledge, these are the first asymptotically good codes on which a single-qutrit non-Clifford gate is
transversal; in characteristic $3$, the earlier construction \cite{GolowichGuruswami} gives a $CCZ$ gate across three
code blocks. Section~\ref{sec:compare} compares the guaranteed constants of our codes with those of
the binary construction of San-Jos\'e \cite{SanJose}, which we follow step by step.

All our constants come from worst-case estimates, and they
lie far below the transversal Singleton bound $2R + 3\delta_Z \le 1$ of \cite{PaperI}. Realistic thresholds and
output error rates at finite length would come from simulating the decoder on explicit codes. At the sizes of
near-term experiments these codes do not compete with the short qutrit codes used for distillation so far
\cite{AnwarCampbellBrowne,CampbellAnwarBrowne,KrishnaTillich,PrakashSaha,SahaPrakash}. Our explicit codes have
thousands of qutrits (Table~\ref{tab:explicit}), and the guarantee of Corollary~\ref{cor:distill} asks for an
input infidelity below a few times $10^{-3}$. We expect these codes to be useful mainly in the last rounds of a
scheme in which short codes first lower the error rate, since those rounds benefit from constant overhead and an
output error exponentially small in $N$. A quantitative comparison with finite-length protocols needs the simulations mentioned above.

Several questions remain open. Even for the codes over $\F_{81}$ in Table~\ref{tab:qutrit}, the exact $\dZ$
is not known, and in Table~\ref{tab:explicit} the bounds on $\dZ$ are far apart. It would
also be useful to implement the level-by-level construction beyond $\mathcal F_2$, and a decoder beyond the
radius of the basic algorithm. The inner map cannot be shortened (Section~\ref{sec:trace}), and a map of length
$9$ with $d_{\rm in} = 5$ would improve only the bound on $\dX$. Nor can the rate be raised within $\F_{81}$ by a
larger compatible set, since no compatible set in $\F_{81}$ has size $3$ (Section~\ref{sec:trace}). Better
constants might come from compatible sets of size $3$ in $\F_{3^6}$ combined with the tower over $\F_{729}$, or
from a version of
Theorem~\ref{thm:qutrit} without puncturing, for instance from the two-divisor outer codes of
Appendix~\ref{app:twodivisor}. A qutrit analogue of the cyclic encoding of \cite{WuLinCheng} is another
possibility.

The codes of Appendix~\ref{app:twodivisor} raise a different question. Their logical form is not
diagonal in any evident basis, so after reduction their logical gate is not obviously a product of copies of $\bar U$. It would be
interesting to determine how many copies of $\bar U$ can be extracted from such a gate by Clifford
operations, which is a question about the subrank of the cubic form.

\section*{Acknowledgements}
The author thanks Prof.\ Prem Saran Satsangi for discussions on qudit magic state distillation and qudit contextuality~\cite{DPS} that motivated this work. The author also thanks T.\ Saha for sharing unpublished notes on qudit CSS-T codes, which
independently obtain the cubic conditions without self-orthogonality
for transversal non-Clifford gates for $p\ge5$. This work was supported by DST-SERB grant (CRG/\allowbreak 2021/\allowbreak 009137).

The author acknowledges the assistance of large language models (Anthropic Claude Fable 5.2 and Opus 5.5) and takes full responsibility for the content of this paper.

\appendix

\section{A family without puncturing}\label{app:twodivisor}

This appendix gives a second family of qutrit codes. It uses the two-divisor outer codes of the
companion paper \cite{PaperI}, which satisfy $(G_3)$ without puncturing. On these codes, too, $U$ is a
transversal non-Clifford gate. Followed by a Pauli correction, which can be removed by repeating
coordinates as in Remark~\ref{rem:repeat}, $U^{\otimes N}$ acts as a logical gate in the third level of the
Clifford hierarchy, non-Clifford in every direction on all but $o(N)$ logical qutrits. The codes also have
higher rate than those of Theorem~\ref{thm:qutrit}. However, their logical gate is
not $\bar U^{\otimes K}$ in any evident logical basis, so the protocol of Section~\ref{sec:distill} does
not directly turn them into a source of copies of $U|+\rangle$.

The idea is as follows. Condition $(G_3)$ asks that $\tau$ vanish when one of the three arguments lies in $W_0$. We
therefore take two divisors $G_0 \le G_1$, with $G_0$ for $W_0$ and $G_1$ for $H$. If $G_0 + 2G_1 \le \Delta_i$, the
residue argument of Section~\ref{sec:ag} gives $(G_3)$. Since $3G_1 \le \Delta_i$ fails, $\tau$ is not forced to vanish
on $H$, and a nonzero logical form is possible without puncturing.

\begin{theorem}[cf.~\cite{PaperI}]\label{thm:tower}
Let $\ell \ge 7$ be a prime power, $q = \ell^2$, and let $\lambda$ be a real number with
$2/(\ell+1) < \lambda < 1/3$. There is a sequence of codes over $\F_q$ satisfying $(G_3)$ with unit
weights, of lengths $N_i = n_i \to \infty$, such that
\begin{gather*}
  \frac{K_i}{N_i} \to \frac{(1-3\lambda)(\ell+1)}{2(\ell-1)}, \qquad
  \liminf \frac{d_{Z,i}}{N_i} \ge \frac{\lambda(\ell+1) - 2}{\ell - 1},
\end{gather*}
and $K_{\tau,i}/K_i \to 1$. The codes are $W_0 = \CL(D_i, G_0) \subseteq H = \CL(D_i, G_1)$ with
$G_0 \le G_1$ supported on $A_i$ and $P_\infty$, $G_0 + 2G_1 \le \Delta_i$, and
$\deg G_1/n_i \to (1-\lambda)(\ell+1)/(2(\ell-1))$.
\end{theorem}

The companion paper \cite{PaperI} proves this on Stichtenoth's Galois closure of the tower. On $\mathcal F_i$ all
but the last claim follow directly from Proposition~\ref{prop:tower}. Put $G_1 = \lfloor(1-\lambda)\Delta_i/2\rfloor$
and $G_0 = \lfloor\lambda\Delta_i\rfloor$, rounding each coefficient down. Then $G_0 \le G_1$ since $\lambda < 1/3$,
$G_0 + 2G_1 \le \Delta_i$, and both are supported on $A_i$ and $P_\infty$. For $a \in W_0$ and $b, c \in H$ the
differential $abc\,\eta$ has poles at most at the places of $D_i$, with residues $a_lb_lc_l$, so $(G_3)$ holds with
unit weights by the residue theorem. Rounding changes the degrees by at most $\deg(A_i + P_\infty) = o(n_i)$, so
$\deg G_1/n_i$ and $\deg G_0/n_i$ tend to $(1-\lambda)(\ell+1)/(2(\ell-1))$ and $\lambda(\ell+1)/(\ell-1)$. For large $i$,
$2g_i - 2 < \deg G_0$ because $\lambda(\ell+1) > 2$, and $\deg G_1 < n_i$ because $(1-\lambda)(\ell+1) < \ell - 1$, so
$K_i = \deg G_1 - \deg G_0$ by Riemann--Roch, and $d_{Z,i} \ge d(W_0^\perp) \ge \deg G_0 - 2g_i + 2$; this gives the
stated limits. The claim $K_{\tau,i}/K_i \to 1$ is proved in \cite{PaperI}. That proof uses only that
$\Delta_i \ge 0$ with unit residues, $\deg\Delta_i = n_i + 2g_i - 2$, $g_i/n_i \to 1/(\ell-1)$ and
$\deg(A_i + P_\infty) = o(n_i)$, which hold on $\mathcal F_i$ by Proposition~\ref{prop:tower}. The $X$-distance is not
discussed in \cite{PaperI}, but it follows at once. An element of
$H \setminus W_0$ is the evaluation of a nonzero $f \in \mathcal L(G_1)$, which has at most $\deg G_1$
zeros, so $d_{X,i} \ge n_i - \deg G_1$ and
\[
  \liminf \frac{d_{X,i}}{N_i} \ge 1 - \frac{(1-\lambda)(\ell+1)}{2(\ell-1)} .
\]

Their logical form is nondegenerate up to $o(N)$ logical qudits \cite{PaperI}. At the rational level
(Remark~\ref{rem:level0}), for $0 \le c_0 < c_1$ and $c_0 + 2c_1 = \ell - 2$, the divisors
$G_j = c_j(A_0 + P_\infty)$ give generalized Reed--Solomon codes with $N = \ell^2 - \ell$,
$K = \Ktau = (c_1 - c_0)(\ell+1)$ and $\dZ = c_0(\ell+1) + 2$, which meet \eqref{eq:bound} with equality
\cite{PaperI}; over $\F_{81}$ this gives $[[72, 20, 12]]_{81}$.

Trace reduction multiplies $K$ by $m$. To show that it also multiplies $\Ktau$ by $m$, we need one more property of the trace map.

\begin{lemma}\label{lem:radical}
In the situation of Proposition~\ref{prop:reduction}, the radical of $\Phi(H)$ is $\Phi(\Rad)$. Hence
the code $(\Phi(H), \Phi(W_0))$ has $K_\tau' = m\Ktau$, that is, its logical form depends on
$m\Ktau$ of its $mK$ logical qutrits.
\end{lemma}
\begin{proof}
By \eqref{eq:traceid} applied coordinatewise, $\tau(\Phi a, \Phi b, \Phi c) = \Tr\tau(a, b, c)$ for
$a, b, c \in \F_q^N$. Let $a \in H$, and suppose that $\Tr\tau(a, b, c) = 0$ for all $b, c \in H$. Replacing $b$ by
$\beta b$ with $\beta \in \F_q$ gives $\Tr(\beta\,\tau(a, b, c)) = 0$ for all $\beta$, so $\tau(a, b, c) = 0$ by
Lemma~\ref{lem:trace}(i). Hence $\Phi(a)$ lies in the radical of $\Phi(H)$ exactly when $a \in \Rad$. As $\Phi$ is injective and
$\F_3$-linear, $K_\tau' = \dim_{\F_3}\Phi(H) - \dim_{\F_3}\Phi(\Rad) = m\Ktau$.
\end{proof}

\begin{theorem}\label{thm:higherrate}
For every $\lambda$ with $1/5 < \lambda < 1/3$ there are qutrit CSS codes of lengths $N_i \to \infty$
satisfying $(G_3)$, with
\[
  \frac{K_i}{N_i} \to \frac{5(1-3\lambda)}{18}, \qquad
  \liminf \frac{d_{Z,i}}{N_i} \ge \frac{5\lambda-1}{36}, \qquad
  \liminf \frac{d_{X,i}}{N_i} \ge \frac{3+5\lambda}{18}, \qquad \frac{K_{\tau,i}}{K_i} \to 1 .
\]
For suitable $z_i$, $Z(z_i)U^{\otimes N_i}$ preserves the code space and acts as a logical gate that is
a Pauli operator on $K_i - K_{\tau,i} = o(N_i)$ logical qutrits and, on the other
$K_{\tau,i}$, a gate of the third level of the Clifford hierarchy that is non-Clifford in every
direction. The limits satisfy $R + 6\delta_Z \ge 1/9$, with $0 < R < 1/9$.
\end{theorem}
\begin{proof}
Theorem~\ref{thm:tower} with $\ell = 9$ applies for $2/(\ell + 1) = 1/5 < \lambda < 1/3$ and gives codes
over $\F_{81}$ with unit weights and $K/N \to 5(1-3\lambda)/8$, $\dZ/N \ge (10\lambda - 2)/8 - o(1)$,
$\dX/N \ge (3 + 5\lambda)/8 - o(1)$ and $\Ktau = K - o(N)$. Apply Proposition~\ref{prop:reduction} with the
map \eqref{eq:phi81}, so $m = 4$, $s = 9$ and $d_{\rm in} = 4$. It multiplies $N$ by $9$ and $K$ by $4$, keeps
$\dZ$, and multiplies $\dX$ by at least $4$; by Lemma~\ref{lem:radical} it also multiplies $\Ktau$ by $4$.
This gives the stated limits. The gate is described by Propositions~\ref{prop:qutritgate}
and~\ref{prop:logicalgate}. Eliminating $\lambda$,
$R + 6\delta_Z \ge \frac{5 - 15\lambda}{18} + \frac{5\lambda - 1}{6} = \frac19$.
\end{proof}

For instance, at the rational level the trace reduction of $[[72, 20, 12]]_{81}$ is a code
$[[648, 80, \dZ]]_3$ with $12 \le \dZ \le 16$ and $\Ktau = K$.

At small rate both families have $\delta_Z \to 1/54$, but the trade-off $\delta_Z \ge 1/54 - R/6$ of
Theorem~\ref{thm:higherrate} is better than the bound $\delta_Z \ge 1/54 - 5R/12$ of
Theorem~\ref{thm:qutrit}, and the rate reaches $1/9$ instead of $2/45$. In exchange, the logical gate is not of
the form $\bar U^{\otimes K}$. By \eqref{eq:phasepoly}, it is a product of single-qutrit gates and of
$CCZ$-type gates, in a pattern given by a nondegenerate cubic form that is not diagonal in any evident
basis. How many copies of $\bar U$ can be extracted from it by Clifford operations is the
subrank question of Section~\ref{sec:conclusion}.

\bibliographystyle{quantum}
\bibliography{refs}

\end{document}